\documentclass[aps,prl,twocolumn,superscriptaddress]{revtex4-2}

\usepackage{hyperref}

\usepackage[T1]{fontenc}
\usepackage{xcolor}
\usepackage{graphicx}
\usepackage{booktabs}
\usepackage{array}
\usepackage{amsfonts}
\usepackage{amsmath}
\usepackage{amssymb}
\usepackage{pgfplots}
\pgfplotsset{compat=1.17}
\usepackage{tikz}

\begin{document}


\title{Seven-Loop Anomalous Dimensions of Charged Operators in Quartic Scalar Theory}


\author{Rijun Huang}
\email{huang@njnu.edu.cn}
\affiliation{School of Physics and Technology, Nanjing Normal University, 
Nanjing 210046, P.R.China}
\author{Qingjun Jin}
\email{qjin@gscaep.ac.cn}
\affiliation{Graduate School of China Academy of Engineering Physics, 
Beijing 100193, P.R.China}
\author{Yi Li}
\email{yili@hubu.edu.cn}
\affiliation{School of Physics, Hubei University, 
Wuhan 430062, P.R.China}
\author{Oliver Schnetz}
\email{schnetz@mi.uni-erlangen.de}
\affiliation{II. Institut f\"ur Theoretische Physik, Universit\"at Hamburg, 
22761 Hamburg, Germany}

\date{\today}

\begin{abstract}
We compute the seven-loop anomalous dimensions of symmetric traceless operators $\phi^Q$ in $O(N)$ quartic scalar theory for arbitrary charge $Q$ and number of field components $N$. At the Wilson-Fisher fixed point, the scaling dimensions of these operators govern the response to anisotropy. An operator product expansion algorithm has been adopted to reduce the calculation to two-point integrals. The standard implementation of graphical functions leaves $279$ of the $132~594$ seven-loop graphs unresolved, and we recover their poles by using the $R^\ast$-operation to relate graphs within each of $147$ vacuum topology classes. The resulting polynomial in $N$ and $Q$ fixes the seven-loop correction at finite charge and provides a test of semiclassical predictions at large charge. In three dimensions, variational perturbation theory gives various harmonic crossover exponents at fixed point. For instance our resummation estimate of quadratic crossover exponent $\phi_2=1.179(1)$ for $N=2$ is consistent with the value $1.17(2)$ measured in $\mathrm{GdAlO}_3$.
\end{abstract}


 \maketitle

\section{\label{sec:introduction}Introduction}

The scaling dimensions of the symmetric traceless rank-$Q$ operator $\phi^Q$ connect the charged spectrum of the $O(N)$ Wilson-Fisher theory to the response of critical systems to anisotropic perturbations. Even a weak anisotropy can change the critical behavior of a system as the correlation length grows. Consider a perturbation of strength $h_Q$ coupled to the rank-$Q$ tensor at the $O(N)$ Wilson-Fisher fixed point. In $d$ dimensions, the scaling dimension $\Delta_Q$ of the tensor fixes the renormalization group (RG) eigenvalue $y_Q=d-\Delta_Q$ of the perturbation. The anisotropy grows at long distances if $y_Q>0$ and decays if $y_Q<0$. As the reduced temperature $t$ approaches zero, the correlation length diverges as $\xi\sim |t|^{-\nu}$. The scaling variable $h_Q\xi^{y_Q}\sim h_Q|t|^{-\phi_Q}$ then relates the operator dimension to the measurable crossover exponent $\phi_Q=\nu y_Q$ \cite{Pelissetto:2000ek,Calabrese:2004ca,DePrato:2003yd}. 

A quadratic anisotropy ($Q=2$) favors some components of the order parameter over others. Its crossover exponent can be measured near the bicritical point of $\mathrm{GdAlO}_3$ \cite{PhysRevLett.38.909}. The third harmonic ($Q=3$) describes secondary ordering in structural and liquid crystal transitions. Experiments on the transition from smectic A to hexatic B \cite{PhysRevLett.57.98,PhysRevLett.57.1012}, on $\mathrm{Rb}_2\mathrm{ZnCl}_4$ crystals \cite{S_R_Andrews_1983,PhysRevB.54.3115}, and on stressed $\mathrm{SrTiO}_3$ \cite{PhysRevLett.38.33} probe this harmonic through different observables. These low harmonics and the operators studied at large charge belong to a single family, $\phi^Q$. Semiclassical predictions constrain the leading powers of $Q$ at each loop order \cite{Arias-Tamargo:2019xld,Badel:2019oxl,Antipin:2020abu,Giombi:2020enj}. At small charge, subleading powers also matter. The five-loop and six-loop calculations \cite{Jin:2022nqq,Bednyakov:2022guj} determined the full charge dependence and allowed direct tests of the semiclassical predictions.

Here we extend this calculation to seven loops for general $N$ and $Q$. The main difficulty is to extract ultraviolet (UV) divergences from correlators with many external legs. Based on the original Operator Product Expansion (OPE) idea \cite{Collins_1984}, an OPE algorithm has been designed \cite{Huang:2024hsn,Huang:2025rdy,Huang:2026jnx} to reduce the renormalization to two-point integrals. Most of these two-point integrals can be evaluated with graphical functions \cite{Schnetz:2013hqa,Golz:2015rea,Panzer:2016snt,Schnetz:2016fhy,Borinsky:2021gkd,Schnetz:2022nsc,Schnetz:2025wtu,Schnetz:2025opm}.
At seven loops, vertices of high degree put some of these integrals beyond the reach of the standard implementation \cite{HP}. We use the $R^\ast$-operation \cite{Chetyrkin:1984xa,Larin:2002sc} to relate their poles to those of other graphs with the same vacuum topology. This step gives access to the full seven-loop polynomial and allows us to test how much the additional order changes the three-dimensional predictions. This seven-loop correction could serve as important input for phenomenological and experimental physics.

\section{\label{sec:theory}Seven-loop calculation}

\paragraph{Operators and observables.}

We consider a massless real scalar field $\phi^a$, $a=1,\ldots,N$, with an $O(N)$-invariant quartic interaction and bare coupling $g_0$ in $d=4-2\epsilon$ Euclidean dimensions. The operator $(\phi^Q)^{i_1\cdots i_Q}=\phi^{i_1}\cdots\phi^{i_Q}$ trace term is a symmetric traceless tensor. Contracting each index with a complex vector $q$ satisfying $q_iq^i=0$ and $q_i\bar q^i=1$ eliminates all traces. We can therefore work with the projection $\varphi^Q=q_{i_1}\cdots q_{i_Q}(\phi^Q)^{i_1\cdots i_Q}=(q_i\phi^i)^Q$. We use dimensional regularization and the $\overline{\mathrm{MS}}$ renormalization scheme, keeping the full $N$ dependence of the index contractions. At the Wilson-Fisher fixed point $g^\ast$, where $\beta(g^\ast)=0$, the scaling dimension is
\begin{equation}
\Delta_Q = \frac{Q(d-2)}{2} + \gamma_{\phi^Q} + Q \gamma_{\phi}~.
\end{equation}
Here $\gamma_{\phi^Q}$ denotes the contribution from the composite insertion alone. Each of the $Q$ fields contributes an additional $\gamma_\phi$. Thus $\Delta_Q$ fixes both the crossover exponent $\phi_Q=\nu(d-\Delta_Q)$ and the order parameter exponent $\beta_Q=\nu\Delta_Q$ (see Supplemental Material).

\paragraph{Reduction to two-point integrals.}

Following the OPE algorithm \cite{Huang:2024hsn}, we take the product of the renormalized operator $\varphi^Q_R(p)$ and the conjugate field $\bar\varphi=Z_\phi^{-1/2}\bar\varphi_0$. For $p^2\gg k^2$, the leading term is
\begin{equation}
\frac{1}{Q!}\varphi^Q_R(p)\bar{\varphi}(k-p)~\sim~ C_Q(p)\frac{1}{(Q-1)!}\varphi^{Q-1}_R(k)+\cdots~.
\end{equation}
This OPE relates the renormalization of operators of successive ranks. Writing $C_Q=R_QC_Q^{\rm bare}$ with $R_Q=Z_{\varphi^Q}Z_\varphi^{1/2}/Z_{\varphi^{Q-1}}$, we fix $R_Q$ by requiring that $C_Q$ be UV finite in the $\overline{\mathrm{MS}}$ scheme. Iterating this relation from the fundamental field to rank $Q$ gives
\begin{equation}
\gamma_{\phi^Q} = -\sum_{i=2}^{Q}\frac{d\ln R_i}{d\ln\mu}~.\label{eqn:rank-sum}
\end{equation}
To extract $C_Q^{\rm bare}$, we take the soft limit of the amputated correlator of $\varphi_0^Q$ with $Q$ conjugate fields. Only irreducible graphs contribute to the required two-point integrals $G_Q$. In these graphs, all $Q$ external $\phi$ legs remain connected when the composite vertex is removed. After deleting $Q-1$ external legs, we obtain the following expression in coordinate space
\begin{equation}
G_Q=\mathbb{U}_v\!\left(\frac{1}{x_Q^{2\lambda}}\right)+\sum_{n=2}^Q\binom{Q-1}{n-1}F_n~,
\end{equation}
with $F_n=(n-1)!\sum_{n_\ell=n-1}^L G_{\rm irre}^{n_\ell{\rm-loop}}$ and $G_{\rm irre}^{n_\ell{\rm-loop}}=\sum_{\Gamma_{\rm irre}}\mathbb{S}_{ym}(\Gamma)\mathbb{C}_f(\Gamma)\mathbb{U}_v(\Gamma)$. The first term in $G_Q$ comes from a single propagator, where $L$ is the highest loop order considered. Moreover, $\mathbb{S}_{ym}$ is the symmetry factor, $\mathbb{C}_f$ the coupling factor, and $\mathbb{U}_v$ the UV divergence \cite{Huang:2025rdy}. We compute these factors with our own code and \textsc{HyperlogProcedures}~\cite{HP}.

\paragraph{Recovering missing poles.}

We evaluate $\mathbb{U}_v(\Gamma)$ using the method of graphical functions. The standard implementation \cite{HP} is optimized for vertices of degree at most four, but our graphs contain a vertex of degree $Q+1$. Of the $132~594$ seven-loop graphs for $Q=2,\ldots,8$, the standard implementation could not determine the $1/\epsilon$ terms for $133$ graphs at $Q=4$ and $146$ at $Q=5$. We need lower-loop graphs of order $L\leq 6$ through $\mathcal{O}(\epsilon^{6-L})$. The finite parts of three six-loop graphs at $Q=4$ also remain unknown at this stage.

For these graphs, we use $R^\ast$-operation \cite{Chetyrkin:1984xa,Larin:2002sc} to separate the overall UV counterterm from the contributions of subdivergences. For a graph $\Gamma_i$ it gives
\begin{equation}
R^\ast\Gamma_i=\sum_{\theta\in W(\Gamma_i)}\sum_{\gamma\in\widetilde{ W}(\Gamma_i)}^{\theta\cap\gamma=\emptyset}(\Delta\theta)(\widetilde{\Delta}\gamma)~
(\Gamma_i/\theta\setminus\gamma)~,
\end{equation}
where $\Delta$ and $\widetilde{\Delta}$ denote the UV and infrared (IR) counterterm operators. The sets $W(\Gamma_i)$ and $\widetilde{W}(\Gamma_i)$ contain the corresponding spinneys, each a collection of disjoint subgraphs. In $\Gamma_i/\theta\setminus\gamma$, we contract the UV subgraphs and delete the IR subgraphs. For the logarithmically divergent two-point graphs considered here, the IR counterterm of the full graph vanishes. Finiteness then implies
\begin{equation}
R^\ast \Gamma_i=\Gamma_i+\Delta(\Gamma_i)+S(\Gamma_i)=\mathcal{O}(\epsilon^0)~,\label{eqn:R-ast}
\end{equation}
where $S(\Gamma_i)$ collects the contributions from lower-loop UV and IR subdivergences.

Suppose that removing the external legs of $\Gamma_1$ and $\Gamma_2$ produces the same vacuum graph. The two graphs have the same overall UV counterterm, although their subdivergences can differ. Subtracting Eq.~\eqref{eqn:R-ast} for the two graphs cancels the common counterterm and gives
\begin{equation}
\Gamma_2=\Gamma_1+S(\Gamma_1)-S(\Gamma_2)+\mathcal{O}(\epsilon^0)~.
\end{equation}
One calculable representative therefore fixes the poles of every graph in its class once the lower-loop subtractions are known. For the unresolved graphs, all UV and IR subdivergences have degree $\omega\leq 0$. The subtractions introduce no tensor numerators, so we can automate the reduction on graphs and evaluate the remaining scalar integrals with graphical functions.

The $279$ unresolved seven-loop graphs fall into $147$ vacuum topology classes. In all but three classes, the standard implementation can evaluate at least one representative. For these three, we obtain one representative per class by combining \emph{rerouting} in \textsc{HyperlogProcedures} (\texttt{ReroutingExample.mw}) with a customized version of \textsc{HyperInt} \cite{Panzer:2014caa}. The modified integration algorithm handles nested singularities in the relevant kernels \cite{singint}. Whenever two members of a class can be evaluated independently, their pole terms provide a check on the $R^\ast$ subtractions.

\paragraph{Six-loop finite parts.}
We evaluate two of the three remaining six-loop graphs directly through $\mathcal{O}(\epsilon^0)$ by $R^\ast$-operation. The third, $G^{(6)}$, enters the subtractions of a calculable seven-loop graph $G^{(7)}$ through $S(G^{(7)})=-\epsilon^{-1}G^{(6)}+\cdots$, where the omitted terms that involve known subdivergences with $L\leq 5$. Equation~\eqref{eqn:R-ast} gives $S(G^{(7)})=-G^{(7)}-\Delta(G^{(7)})+\mathcal{O}(\epsilon^0)$. The factor $1/\epsilon$ thus makes the finite part of $G^{(6)}$ accessible through the simple pole of the seven-loop subtraction.

\section{\label{sec:result}Results and applications}

\paragraph{Charge dependence.}
The seven-loop contribution to $\gamma_{\phi^Q}$ is a polynomial of degree eight in $Q$ with no constant term. Since $F_n$ first contributes at $n-1$ loops, only terms with $n\leq 8$ enter $G_Q$ at this order. The binomial weights have degree at most seven in $Q$, and the sum over ranks in Eq.~\eqref{eqn:rank-sum} raises the degree by one. The vanishing composite contribution at $Q=1$ and the results for $Q=2,\ldots,8$ therefore determine all eight coefficients. The leading term, $12288\,g^7Q^8$, is independent of $N$, while the coefficient of $g^7Q^7$ is linear in $N$. These two terms can be tested separately against semiclassical predictions.
The full polynomial in Supplemental Material also allows comparisons with large-$N$ expansions and gives the correction at any finite charge without further graph calculations.

\begin{figure}
\centering
\begin{tikzpicture}
\node at (0,0) {
\begin{tikzpicture}
\begin{axis}[
    width=5cm,
    height=9.5cm,
    xmin=-0.5, xmax=10.5,
    ymin=0.98, ymax=1.65,
    xtick={0,1,2,3,4,5,6,7,8,9,10},
    xticklabels={0,,2,,4,,6,,8,,10},
    ytick={1,1.05,1.1,1.15,1.2,1.25,1.3,1.35,1.4,1.45,1.5,1.55,1.6,1.7,1.75,1.8},
    yticklabels={1.0,,1.1,,1.2,,1.3,,1.4,,1.5,,1.6},
    grid=major,
    grid style={dashed,gray!30},
    legend pos=north west, 
    legend cell align={left},
    legend style={draw=none, fill=none},
    tick label style={font=\footnotesize},
    label style={font=\footnotesize},
]
\addplot[
    only marks, 
    mark=*,
    mark size=1.2pt,
    mark options={fill=blue!50,draw=blue!50},
    line width=1px,
    color=lightgray!50,
] table {
x y
0 0.9955387
1 1.08836
2 1.173605
3 1.250849
4 1.320275
5 1.38237
6 1.437761
7 1.487116
8 1.53102
9 1.56995
10 1.604616
};
\addplot[
    only marks, 
    mark=*,
    mark size=1.2pt,
    mark options={fill=red!50,draw=red!50},
    line width=1px,
    color=red!50,
] table {
x y
0 0.9962839
1 1.088175
2 1.173999
3 1.252828
4 1.324347
5 1.388675
6 1.446201
7 1.497455
8 1.543026
9 1.583505
10 1.619459
};
\addplot[
    only marks, 
    mark=*,
    mark size=1.2pt,
    mark options={fill=orange!50,draw=orange!50},
    line width=1px,
    color=orange!50,
] table {
x y
0 0.9968753
1 1.089342
2 1.176386
3 1.256874
4 1.329792
5 1.395401
6 1.454094
7 1.506355
8 1.552736
9 1.59381
10 1.630148
};
\addplot[
    only marks, 
    mark=*,
    mark size=1.2pt,
    mark options={fill=green!50!black,draw=green!50!black},
    line width=1px,
    color=green!50!black,
] table {
x y
0 0.9976589
1 1.089734
2 1.177178
3 1.258517
4 1.332926
5 1.40016
6 1.460322
7 1.513753
8 1.560951
9 1.602491
10 1.638974
};
\addplot[
    only marks, 
    mark=*,
    mark size=1.2pt,
    mark options={fill=violet!50,draw=violet!50},
    line width=1px,
    color=violet!50,
] table {
x y
0 0.997858
1 1.090309
2 1.178515
3 1.260529
4 1.335738
5 1.403838
6 1.464811
7 1.518895
8 1.566528
9 1.608272
10 1.644749
};
\end{axis}
\end{tikzpicture}
};
\node at (4.35,2.37) {
\begin{tikzpicture}
\begin{axis}[
    width=5cm,
    height=4.76cm,
    xmin=9.5, xmax=20.5,
    ymin=1.58, ymax=1.85,
    xtick={10,11,12,13,14,15,16,17,18,19,20},
    xticklabels={10,,12,,14,,16,,18,,20},
    ytick={1.6,1.65,1.7,1.75,1.8},
    yticklabels={1.6,,1.7,,1.8},
    yticklabel pos=right,
    ytick pos=right,
    grid=major,
    grid style={dashed,gray!30},
    legend pos=north west, 
    legend cell align={left},
    legend style={draw=none, fill=none},
    tick label style={font=\footnotesize},
    label style={font=\footnotesize},
]
\addplot[
    only marks, 
    mark=*,
    mark size=1.2pt,
    mark options={fill=blue!50,draw=blue!50},
    line width=1px,
    color=blue!50,
] table {
x y
10 1.604616
11 1.635569
12 1.663272
13 1.688127
14 1.71048
15 1.730631
16 1.748841
17 1.765336
18 1.780311
19 1.793938
20 1.806366
};
\addplot[
    only marks, 
    mark=*,
    mark size=1.2pt,
    mark options={fill=red!50,draw=red!50},
    line width=1px,
    color=red!50,
] table {
x y
10 1.619459
11 1.651412
12 1.67984
13 1.705168
14 1.727774
15 1.747989
16 1.766103
17 1.782369
18 1.797008
19 1.810212
20 1.822147
};
\addplot[
    only marks, 
    mark=*,
    mark size=1pt,
    mark options={fill=orange!50,draw=orange!50},
    line width=1.2px,
    color=orange!50,
] table {
x y
10 1.630148
11 1.662288
12 1.690728
13 1.715921
14 1.738269
15 1.758128
16 1.775809
17 1.791586
18 1.805694
19 1.81834
20 1.829702
};
\addplot[
    only marks, 
    mark=*,
    mark size=1.2pt,
    mark options={fill=green!50!black,draw=green!50!black},
    line width=1px,
    color=green!50!black,
] table {
x y
10 1.638974
11 1.670987
12 1.699049
13 1.723673
14 1.745321
15 1.764394
16 1.781239
17 1.796155
18 1.809403
19 1.821202
20 1.831745
};
\addplot[
    only marks, 
    mark=*,
    mark size=1.2pt,
    mark options={fill=violet!50,draw=violet!50},
    line width=1px,
    color=violet!50,
] table {
x y
10 1.644749
11 1.676583
12 1.704367
13 1.728644
14 1.749893
15 1.768538
16 1.784943
17 1.799421
18 1.812239
19 1.823626
20 1.833777
};
\end{axis}
\end{tikzpicture}
};
\node at (4.33,-1.85) {
\begin{tikzpicture}
\begin{axis}[
    width=5cm,
    height=5.7cm,
    xmin=90, xmax=1010,
    ymin=1.959, ymax=2.001,
    xtick={100,200,300,400,500,600,700,800,900,1000},
    xticklabels={100,,300,,,600,,,900,},
    ytick={1.96,1.97,1.98,1.99,2},
    yticklabels={1.96,,1.98,,2.00},
    yticklabel pos=right,
    ytick pos=right,
    grid=major,
    grid style={dashed,gray!30},
    legend pos=north west, 
    legend cell align={left},
    legend style={draw=none, fill=none},
    tick label style={font=\footnotesize},
    label style={font=\footnotesize},
]
\addplot[
    mark=none,
    mark size=1.2pt,
    mark options={fill=blue!50,draw=blue!50},
    line width=1px,
    color=blue!50,
] table {
x y
10 1.604616
20 1.806366
30 1.886739
40 1.925391
50 1.94665
60 1.959533
70 1.967927
80 1.973709
90 1.977874
100 1.980984
110 1.983375
120 1.98526
130 1.986778
140 1.988022
150 1.989058
160 1.989932
170 1.990679
180 1.991323
190 1.991884
200 1.992377
210 1.992814
220 1.993202
230 1.993551
240 1.993865
250 1.994149
260 1.994408
270 1.994644
280 1.994861
290 1.995061
300 1.995245
310 1.995416
320 1.995575
330 1.995723
340 1.995861
350 1.99599
360 1.996112
370 1.996226
380 1.996333
390 1.996435
400 1.99653
410 1.996621
420 1.996707
430 1.996788
440 1.996866
450 1.99694
460 1.99701
470 1.997077
480 1.997142
490 1.997203
500 1.997262
510 1.997318
520 1.997372
530 1.997424
540 1.997473
550 1.997521
560 1.997567
570 1.997611
580 1.997654
590 1.997695
600 1.997735
610 1.997773
620 1.997811
630 1.997846
640 1.997881
650 1.997914
660 1.997947
670 1.997978
680 1.998009
690 1.998039
700 1.998067
710 1.998095
720 1.998122
730 1.998149
740 1.998174
750 1.998199
760 1.998223
770 1.998247
780 1.99827
790 1.998292
800 1.998314
810 1.998335
820 1.998356
830 1.998376
840 1.998396
850 1.998415
860 1.998433
870 1.998452
880 1.99847
890 1.998487
900 1.998504
910 1.998521
920 1.998537
930 1.998553
940 1.998569
950 1.998584
960 1.998599
970 1.998613
980 1.998628
990 1.998642
1000 1.998655
};
\addplot[
    mark=none,
    mark size=1.2pt,
    mark options={fill=red!50,draw=red!50},
    line width=1px,
    color=red!50,
] table {
x y
10 1.619459
20 1.822147
30 1.896102
40 1.929016
50 1.946217
60 1.956347
70 1.962885
80 1.967419
90 1.970746
100 1.973302
110 1.975338
120 1.977007
130 1.978409
140 1.97961
150 1.980654
160 1.981574
170 1.982394
180 1.983131
190 1.983799
200 1.984408
210 1.984967
220 1.985482
230 1.985959
240 1.986402
250 1.986816
260 1.987203
270 1.987567
280 1.987908
290 1.98823
300 1.988535
310 1.988823
320 1.989096
330 1.989355
340 1.989602
350 1.989837
360 1.990062
370 1.990276
380 1.990481
390 1.990677
400 1.990865
410 1.991045
420 1.991218
430 1.991384
440 1.991544
450 1.991698
460 1.991847
470 1.99199
480 1.992128
490 1.992261
500 1.99239
510 1.992514
520 1.992634
530 1.992751
540 1.992863
550 1.992973
560 1.993078
570 1.993181
580 1.993281
590 1.993378
600 1.993472
610 1.993563
620 1.993652
630 1.993738
640 1.993822
650 1.993904
660 1.993983
670 1.99406
680 1.994136
690 1.99421
700 1.994281
710 1.994351
720 1.994419
730 1.994486
740 1.994551
750 1.994615
760 1.994676
770 1.994737
780 1.994796
790 1.994854
800 1.994911
810 1.994966
820 1.99502
830 1.995073
840 1.995125
850 1.995176
860 1.995226
870 1.995274
880 1.995322
890 1.995369
900 1.995414
910 1.995459
920 1.995503
930 1.995546
940 1.995589
950 1.99563
960 1.995671
970 1.995711
980 1.99575
990 1.995789
1000 1.995827
};
\addplot[
    mark=none,
    mark size=1pt,
    mark options={fill=orange!50,draw=orange!50},
    line width=1.2px,
    color=orange!50,
] table {
x y
10 1.630148
20 1.829702
30 1.898459
40 1.927981
50 1.943166
60 1.952159
70 1.958105
80 1.962384
90 1.965666
100 1.968306
110 1.970506
120 1.972387
130 1.974027
140 1.975476
150 1.976772
160 1.977941
170 1.979002
180 1.979972
190 1.980862
200 1.981682
210 1.98244
220 1.983143
230 1.983797
240 1.984407
250 1.984976
260 1.98551
270 1.98601
280 1.98648
290 1.986922
300 1.98734
310 1.987733
320 1.988106
330 1.988458
340 1.988792
350 1.989109
360 1.98941
370 1.989696
380 1.989969
390 1.990228
400 1.990476
410 1.990713
420 1.990939
430 1.991155
440 1.991362
450 1.99156
460 1.99175
470 1.991932
480 1.992107
490 1.992275
500 1.992437
510 1.992592
520 1.992742
530 1.992886
540 1.993025
550 1.993158
560 1.993284
570 1.993404
580 1.993519
590 1.993629
600 1.993736
610 1.993838
620 1.993938
630 1.994034
640 1.994127
650 1.994217
660 1.994305
670 1.99439
680 1.994472
690 1.994552
700 1.994629
710 1.994704
720 1.994778
730 1.994849
740 1.994918
750 1.994985
760 1.995051
770 1.995114
780 1.995176
790 1.995237
800 1.995296
810 1.995354
820 1.99541
830 1.995465
840 1.995518
850 1.99557
860 1.995621
870 1.995671
880 1.99572
890 1.995767
900 1.995814
910 1.995859
920 1.995904
930 1.995947
940 1.99599
950 1.996032
960 1.996072
970 1.996112
980 1.996152
990 1.99619
1000 1.996228
};
\addplot[
    mark=none,
    mark size=1.2pt,
    mark options={fill=green!50!black,draw=green!50!black},
    line width=1px,
    color=green!50!black,
] table {
x y
10 1.638974
20 1.831745
30 1.894786
40 1.922448
50 1.937641
60 1.947329
70 1.954142
80 1.959257
90 1.963276
100 1.966538
110 1.969251
120 1.971548
130 1.973523
140 1.97524
150 1.97675
160 1.978087
170 1.979281
180 1.980352
190 1.98132
200 1.982199
210 1.983
220 1.983734
230 1.984408
240 1.985029
250 1.985603
260 1.986136
270 1.986632
280 1.987093
290 1.987525
300 1.987929
310 1.988308
320 1.988665
330 1.989
340 1.989317
350 1.989616
360 1.989899
370 1.990168
380 1.990422
390 1.990664
400 1.990894
410 1.991113
420 1.991322
430 1.991522
440 1.991712
450 1.991895
460 1.992069
470 1.992237
480 1.992397
490 1.992551
500 1.992699
510 1.992841
520 1.992978
530 1.99311
540 1.993237
550 1.993359
560 1.993477
570 1.993591
580 1.993701
590 1.993808
600 1.993911
610 1.99401
620 1.994106
630 1.9942
640 1.99429
650 1.994378
660 1.994463
670 1.994545
680 1.994626
690 1.994703
700 1.994779
710 1.994852
720 1.994924
730 1.994994
740 1.995061
750 1.995127
760 1.995191
770 1.995254
780 1.995315
790 1.995374
800 1.995432
810 1.995488
820 1.995543
830 1.995597
840 1.99565
850 1.995701
860 1.995751
870 1.9958
880 1.995848
890 1.995895
900 1.99594
910 1.995985
920 1.996029
930 1.996072
940 1.996114
950 1.996155
960 1.996195
970 1.996234
980 1.996273
990 1.996311
1000 1.996348
};
\addplot[
    mark=none,
    mark size=1.2pt,
    mark options={fill=violet!50,draw=violet!50},
    line width=1px,
    color=violet!50,
] table {
x y
10 1.644749
20 1.833777
30 1.894068
40 1.920506
50 1.935254
60 1.944883
70 1.951824
80 1.957151
90 1.961409
100 1.964908
110 1.967843
120 1.970342
130 1.972497
140 1.974373
150 1.97602
160 1.977476
170 1.978773
180 1.979934
190 1.980979
200 1.981924
210 1.982782
220 1.983564
230 1.98428
240 1.984938
250 1.985544
260 1.986104
270 1.986623
280 1.987105
290 1.987554
300 1.987972
310 1.988364
320 1.988732
330 1.989077
340 1.9894
350 1.989704
360 1.989991
370 1.990262
380 1.99052
390 1.990763
400 1.990995
410 1.991215
420 1.991424
430 1.991624
440 1.991815
450 1.991997
460 1.992172
470 1.992338
480 1.992498
490 1.992652
500 1.992799
510 1.992941
520 1.993077
530 1.993208
540 1.993334
550 1.993456
560 1.993573
570 1.993686
580 1.993795
590 1.993901
600 1.994003
610 1.994101
620 1.994197
630 1.994289
640 1.994379
650 1.994466
660 1.99455
670 1.994631
680 1.994711
690 1.994788
700 1.994862
710 1.994935
720 1.995006
730 1.995074
740 1.995141
750 1.995206
760 1.99527
770 1.995332
780 1.995392
790 1.99545
800 1.995507
810 1.995563
820 1.995617
830 1.995671
840 1.995722
850 1.995773
860 1.995822
870 1.995871
880 1.995918
890 1.995964
900 1.996009
910 1.996053
920 1.996096
930 1.996138
940 1.99618
950 1.99622
960 1.99626
970 1.996299
980 1.996337
990 1.996374
1000 1.99641
};
\end{axis}
\end{tikzpicture}
};
\node at (6.2,-0.5) {
\begin{tikzpicture}
\begin{axis}[
    width=2.2cm,
    height=2.2cm,
    xmin=995, xmax=1000,
    ymin=1.9961, ymax=1.99655,
    xtick=\empty,
    xticklabels={},
    ytick=\empty,
    yticklabels={},
    yticklabel pos=right,
    ytick pos=right,
    grid=none,
    grid style={dashed,gray!30},
    legend pos=north west, 
    legend cell align={left},
    legend style={draw=none, fill=none},
    tick label style={font=\footnotesize},
    label style={font=\footnotesize},
    axis line style={draw=gray!50},
]
\addplot[
    mark=none,
    mark size=1pt,
    mark options={fill=orange!50,draw=orange!50},
    line width=1.2px,
    color=orange!50,
] table {
x y
995 1.996209
996 1.996213
997 1.996216
998 1.99622
999 1.996224
1000 1.996228
};
\addplot[
    mark=none,
    mark size=1.2pt,
    mark options={fill=green!50!black,draw=green!50!black},
    line width=1px,
    color=green!50!black,
] table {
x y
995 1.99633
996 1.996333
997 1.996337
998 1.996341
999 1.996344
1000 1.996348
};
\addplot[
    mark=none,
    mark size=1.2pt,
    mark options={fill=violet!50,draw=violet!50},
    line width=1px,
    color=violet!50,
] table {
x y
995 1.996392
996 1.996396
997 1.996399
998 1.996403
999 1.996407
1000 1.99641
};
\end{axis}
\end{tikzpicture}
};
\node at (1.25,-1.6) {\bf\footnotesize {\color{blue!50} 3-loop}};
\node at (1.25,-2) {\bf\footnotesize {\color{red!50} 4-loop}};
\node at (1.25,-2.4) {\bf\footnotesize {\color{orange!50} 5-loop}};
\node at (1.25,-2.8) {\bf\footnotesize {\color{green!50!black} 6-loop}};
\node at (1.25,-3.2) {\bf\footnotesize {\color{violet!50} 7-loop}};
\draw [thick, ->,gray!50] (5.83,-0.09) to [out=0,in=130](6.2,-0.3);
\end{tikzpicture}
\caption{Quadratic crossover exponent $\phi_2$ versus $N$ in three dimensions. Colors distinguish VPT estimates from three to seven loops. The inset magnifies the region near $N{=}1000$.\label{fig:crossover-phi2-all-loop}}
\end{figure}
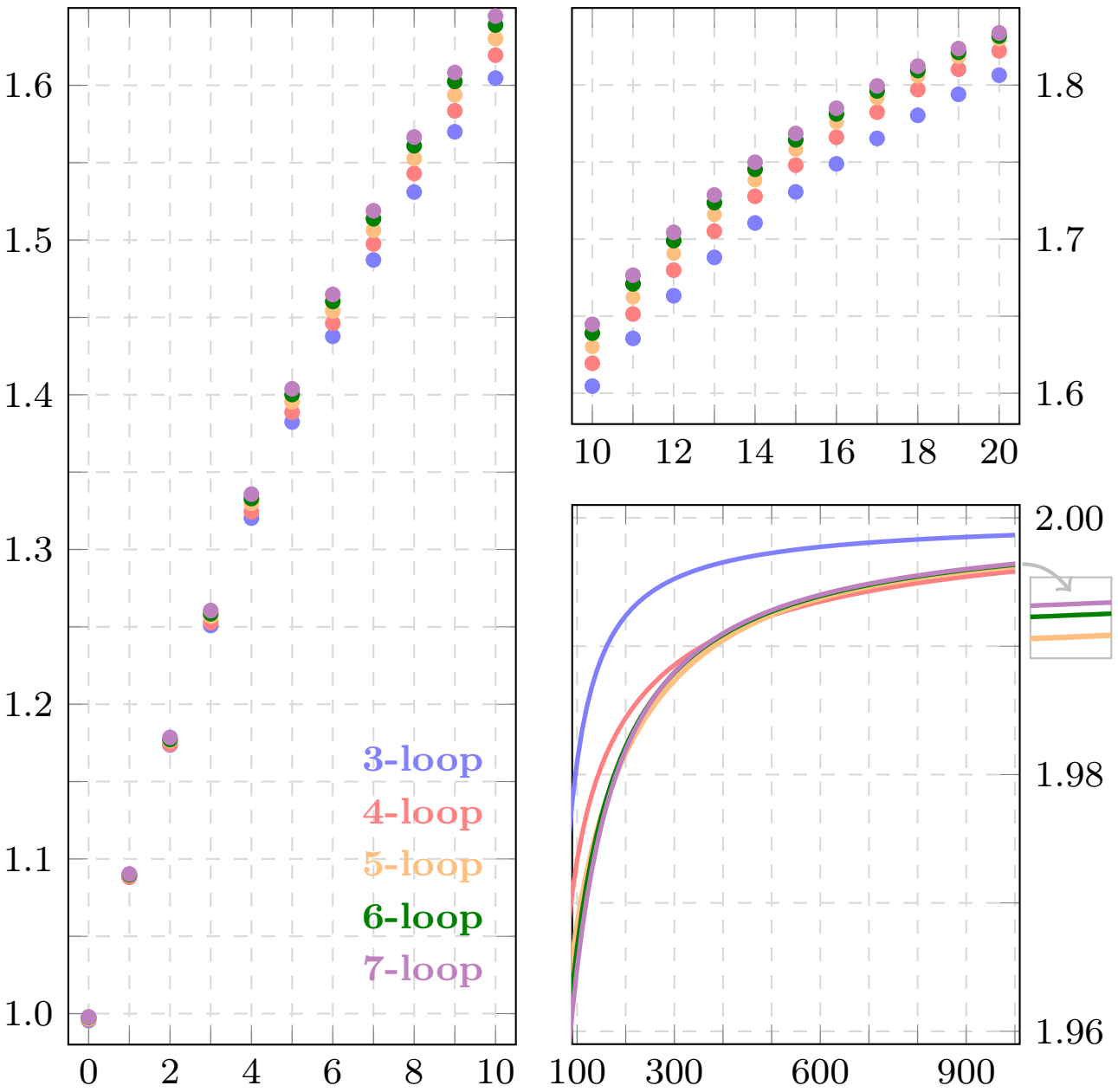
%

\paragraph{Resummation in three dimensions.}
We use variational perturbation theory (VPT) \cite{Kleinert:2001ax} to estimate critical exponents at the three-dimensional Wilson-Fisher fixed point. For a series in the bare coupling, $f^{(L)}(g_0)=\sum_{n=0}^L f_n g_0^n$, the VPT approximant is
\begin{equation}
F^{(L)}(g_0,s,q)=\sum_{n=0}^L\sum_{m=0}^{L-n}C_m^{-nq}(-\sigma)^m f_n s^n~,
\end{equation}
where $\sigma=1-(s/g_0)^{1/q}$ and $C_m^\alpha$ is a generalized binomial coefficient. We take the strong coupling limit and fix $s$ by imposing stationarity or the turning point condition. The variational exponent $q$ satisfies $\omega=\epsilon/q$ and is fixed by $\beta(\infty)=0$. Here $\beta(g_0)$ denotes the resummed logarithmic derivative $d\ln f/d\ln g_0$. Pad\'e and Pad\'e-Borel approximants provide additional checks.

Figure~\ref{fig:crossover-phi2-all-loop} shows how the estimate of $\phi_2$ changes from three to seven loops. For most values of $N$ shown, the change from six to seven loops is smaller than the change from five to six. The opposite holds at several values, including $N=2$ and $3$. We use the change between the last two VPT orders to estimate the sensitivity to truncation. This measure alone cannot quantify the uncertainty associated with the choice of resummation method.

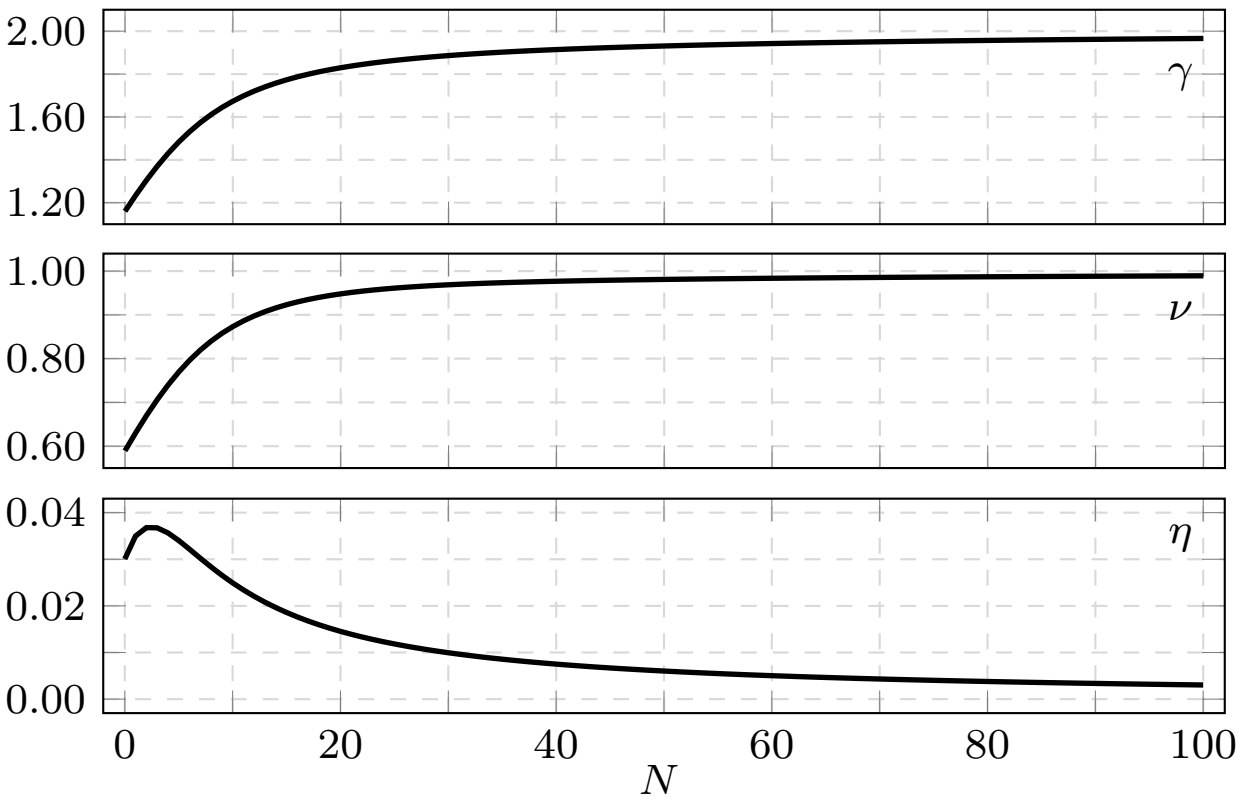
\begin{figure}
\centering
\begin{tikzpicture}
\node at (0,0) {
\begin{tikzpicture}
\begin{axis}[
    width=9cm,
    height=3cm,
    xmin=-2, xmax=102,
    ymin=-0.003, ymax=0.043,
    xtick={0,10,20,30,40,50,60,70,80,90,100},
    xticklabels={0,,20,,40,,60,,80,,100},
    ytick={0,0.01,0.02,0.03,0.04},
    yticklabels={0.00,,0.02,,0.04},
    scaled ticks=false,
    grid=major,
    grid style={dashed,gray!30},
    legend pos=north west, 
    legend cell align={left},
    legend style={draw=none, fill=none},
    tick label style={font=\footnotesize},
    label style={font=\footnotesize},
]
\addplot[
    mark=none,
    mark size=1.2pt,
    mark options={fill=blue!50,draw=blue!50},
    line width=1px,
    color=black,
] table {
x y
0 0.0300504
1 0.0349898
2 0.0367859
3 0.0367428
4 0.0356576
5 0.0340257
6 0.0321538
7 0.0302271
8 0.0283512
9 0.0265803
10 0.0249373
11 0.0234274
12 0.0220465
13 0.0207865
14 0.0196374
15 0.0185889
16 0.0176312
17 0.0167551
18 0.0159521
19 0.0152147
20 0.0145361
21 0.0139104
22 0.0133321
23 0.0127966
24 0.0122996
25 0.0118376
26 0.011407
27 0.0110052
28 0.0106294
29 0.0102773
30 0.0099469
31 0.0096364
32 0.009344
33 0.0090684
34 0.0088081
35 0.008562
36 0.008329
37 0.0081081
38 0.0078984
39 0.0076992
40 0.0075096
41 0.007329
42 0.0071568
43 0.0069925
44 0.0068354
45 0.0066853
46 0.0065415
47 0.0064038
48 0.0062718
49 0.0061451
50 0.0060234
51 0.0059064
52 0.0057939
53 0.0056856
54 0.0055813
55 0.0054808
56 0.0053839
57 0.0052903
58 0.0052
59 0.0051127
60 0.0050283
61 0.0049466
62 0.0048676
63 0.0047911
64 0.004717
65 0.0046452
66 0.0045755
67 0.0045079
68 0.0044423
69 0.0043786
70 0.0043168
71 0.0042566
72 0.0041981
73 0.0041413
74 0.0040859
75 0.0040321
76 0.0039796
77 0.0039286
78 0.0038788
79 0.0038303
80 0.003783
81 0.0037368
82 0.0036918
83 0.0036479
84 0.003605
85 0.0035631
86 0.0035222
87 0.0034823
88 0.0034432
89 0.003405
90 0.0033677
91 0.0033312
92 0.0032954
93 0.0032605
94 0.0032263
95 0.0031928
96 0.00316
97 0.0031278
98 0.0030963
99 0.0030655
100 0.0030353
};
\end{axis}
\end{tikzpicture}
};
\node at (-0.09,1.7) {
\begin{tikzpicture}
\begin{axis}[
    width=9cm,
    height=3cm,
    xmin=-2, xmax=102,
    ymin=0.55, ymax=1.04,
    xtick={0,10,20,30,40,50,60,70,80,90,100},
    xticklabels={},
    ytick={0.6,0.7,0.8,0.9,1},
    yticklabels={0.60,,0.80,,1.00},
    scaled ticks=false,
    grid=major,
    grid style={dashed,gray!30},
    legend pos=north west, 
    legend cell align={left},
    legend style={draw=none, fill=none},
    tick label style={font=\footnotesize},
    label style={font=\footnotesize},
]
\addplot[
    mark=none,
    mark size=1.2pt,
    mark options={fill=blue!50,draw=blue!50},
    line width=1px,
    color=black,
] table {
x y
0 0.5893399
1 0.630981
2 0.6702165
3 0.7066403
4 0.7399283
5 0.7698983
6 0.7965258
7 0.8199281
8 0.840327
9 0.8580066
10 0.8732756
11 0.88644
12 0.8977864
13 0.9075735
14 0.9160288
15 0.9233494
16 0.9297039
17 0.9352359
18 0.9400668
19 0.9442994
20 0.9480202
21 0.9513024
22 0.9542078
23 0.9567885
24 0.9590889
25 0.9611465
26 0.9629932
27 0.9646563
28 0.9661591
29 0.9675214
30 0.9687606
31 0.9698912
32 0.970926
33 0.971876
34 0.9727508
35 0.9735587
36 0.9743069
37 0.9750017
38 0.9756487
39 0.9762527
40 0.9768179
41 0.9773483
42 0.977847
43 0.978317
44 0.978761
45 0.9791812
46 0.9795798
47 0.9799585
48 0.980319
49 0.9806628
50 0.9809912
51 0.9813054
52 0.9816065
53 0.9818954
54 0.982173
55 0.9824401
56 0.9826974
57 0.9829457
58 0.9831853
59 0.983417
60 0.9836412
61 0.9838583
62 0.9840688
63 0.9842731
64 0.9844714
65 0.9846641
66 0.9848516
67 0.985034
68 0.9852116
69 0.9853848
70 0.9855535
71 0.9857182
72 0.985879
73 0.9860359
74 0.9861893
75 0.9863393
76 0.9864859
77 0.9866293
78 0.9867697
79 0.9869072
80 0.9870419
81 0.9871738
82 0.9873031
83 0.9874299
84 0.9875542
85 0.9876761
86 0.9877958
87 0.9879132
88 0.9880286
89 0.9881418
90 0.988253
91 0.9883622
92 0.9884696
93 0.9885751
94 0.9886788
95 0.9887807
96 0.988881
97 0.9889796
98 0.9890766
99 0.9891721
100 0.989266
};
\end{axis}
\end{tikzpicture}
};
\node at (-0.09,3.3) {
\begin{tikzpicture}
\begin{axis}[
    width=9cm,
    height=3cm,
    xmin=-2, xmax=102,
    ymin=1.1, ymax=2.1,
    xtick={0,10,20,30,40,50,60,70,80,90,100},
    xticklabels={},
    ytick={1.2,1.4,1.6,1.8,2},
    yticklabels={1.20,,1.60,,2.00},
    scaled ticks=false,
    grid=major,
    grid style={dashed,gray!30},
    legend pos=north west, 
    legend cell align={left},
    legend style={draw=none, fill=none},
    tick label style={font=\footnotesize},
    label style={font=\footnotesize},
]
\addplot[
    mark=none,
    mark size=1.2pt,
    mark options={fill=blue!50,draw=blue!50},
    line width=1px,
    color=black,
] table {
x y
0 1.160114
1 1.235205
2 1.305708
3 1.370921
4 1.430421
5 1.484062
6 1.531942
7 1.574357
8 1.61174
9 1.644593
10 1.673436
11 1.698773
12 1.721066
13 1.740728
14 1.758122
15 1.773559
16 1.787307
17 1.799597
18 1.810622
19 1.820549
20 1.829519
21 1.837653
22 1.845055
23 1.851812
24 1.858
25 1.863686
26 1.868925
27 1.873766
28 1.878253
29 1.882421
30 1.886303
31 1.889928
32 1.89332
33 1.896502
34 1.899492
35 1.902308
36 1.904965
37 1.907477
38 1.909854
39 1.91211
40 1.914252
41 1.91629
42 1.918232
43 1.920084
44 1.921853
45 1.923545
46 1.925165
47 1.926718
48 1.928208
49 1.929639
50 1.931015
51 1.932339
52 1.933615
53 1.934844
54 1.93603
55 1.937176
56 1.938282
57 1.939352
58 1.940387
59 1.941389
60 1.94236
61 1.943301
62 1.944213
63 1.945099
64 1.945959
65 1.946794
66 1.947605
67 1.948394
68 1.949162
69 1.949909
70 1.950636
71 1.951344
72 1.952034
73 1.952706
74 1.953361
75 1.954001
76 1.954624
77 1.955233
78 1.955827
79 1.956407
80 1.956974
81 1.957528
82 1.958069
83 1.958598
84 1.959116
85 1.959622
86 1.960116
87 1.960601
88 1.961075
89 1.961539
90 1.961994
91 1.962439
92 1.962875
93 1.963302
94 1.963721
95 1.964131
96 1.964533
97 1.964928
98 1.965315
99 1.965694
100 1.966066
};
\end{axis}
\end{tikzpicture}
};
\node at (3.7,0.6) {\footnotesize $\eta$};
\node at (3.7,2.1) {\footnotesize $\nu$};
\node at (3.7,3.65) {\footnotesize $\gamma$};
\node at (0.25,-1) {\footnotesize $N$};
\end{tikzpicture}
\caption{Seven-loop VPT estimates of $\gamma$ (top), $\nu$ (middle), and $\eta$ (bottom) as functions of $N$ in three dimensions.\label{fig:critical-exponents-L7}}
\end{figure}

\begin{figure}
\centering
\begin{tikzpicture}
\node at (0,0) {
\begin{tikzpicture}
\begin{axis}[
    width=9cm,
    height=5cm,
    xmin=-0.2, xmax=10.2,
    ymin=0.5, ymax=10,
    xtick={0,1,2,3,4,5,6,7,8,9,10},
    xticklabels={0,1,2,3,4,5,6,7,8,9,10},
    ytick={0,1,2,3,4,5,6,7,8,9,10},
    yticklabels={,,2,,4,,6,,8,,10},
    scaled ticks=false,
    grid=major,
    grid style={dashed,gray!30},
    legend pos=north west, 
    legend cell align={left},
    legend style={draw=none, fill=none,legend columns=-1,legend cell align=left,column sep=0em,at={(0.54,1.15)},anchor=north,},
    tick label style={font=\footnotesize},
    label style={font=\footnotesize},
]
\addplot[
    only marks, 
    mark=o,
    mark size=1.3pt,
    mark options={fill=black!50,draw=black},
    line width=0.5px,
    color=gray!30,
] table {
x y
0 1.306821
1 1.272042
2 1.24159
3 1.216166
4 1.194774
5 1.176593
6 1.161
7 1.147526
8 1.135811
9 1.125571
10 1.116575
};
\addlegendentry{\scriptsize $Q=2$~~};
\addplot[
    only marks, 
    mark=triangle,
    mark size=1.5pt,
    mark options={fill=black!50,draw=black,rotate=180},
    line width=0.5px,
    color=gray!30,
] table {
x y
0 2.286351
1 2.198304
2 2.12117
3 2.054238
4 1.998647
5 1.951981
6 1.912258
7 1.878102
8 1.84849
9 1.822641
10 1.799939
};
\addlegendentry{\scriptsize $Q=3$~~};
\addplot[
    only marks, 
    mark=triangle,
    mark size=1.5pt,
    mark options={fill=black,draw=black},
    line width=0.5px,
    color=gray!30,
] table {
x y
0 3.410162
1 3.259967
2 3.127599
3 3.011463
4 2.910874
5 2.826945
6 2.755644
7 2.694344
8 2.641164
9 2.594686
10 2.553805
};
\addlegendentry{\scriptsize $Q=4$~~};
\addplot[
    only marks, 
    mark=halfcircle*,
    mark size=1.3pt,
    mark options={fill=black,draw=black},
    line width=0.5px,
    color=gray!30,
] table {
x y
0 4.646567
1 4.431199
2 4.239702
3 4.069904
4 3.920112
5 3.790612
6 3.681384
7 3.587476
8 3.50593
9 3.434566
10 3.3717
};
\addlegendentry{\scriptsize $Q=5$~~};
\addplot[
    only marks, 
    mark=pentagon,
    mark size=1.5pt,
    mark options={fill=black,draw=black},
    line width=0.5px,
    color=gray!30,
] table {
x y
0 5.970858
1 5.691058
2 5.439892
3 5.214804
4 5.014066
5 4.836029
6 4.682317
7 4.550948
8 4.436818
9 4.336827
10 4.248628
};
\addlegendentry{\scriptsize $Q=6$~~};
\addplot[
    only marks, 
    mark=square,
    mark size=1.2pt,
    mark options={fill=black,draw=black},
    line width=0.5px,
    color=gray!30,
] table {
x y
0 7.36399
1 7.022623
2 6.713333
3 6.433323
4 6.181025
5 5.955016
6 5.753644
7 5.579691
8 5.429121
9 5.297132
10 5.180589
};
\addlegendentry{\scriptsize $Q=7$~~};
\addplot[
    only marks, 
    mark=diamond,
    mark size=1.5pt,
    mark options={fill=black,draw=black},
    line width=0.5px,
    color=gray!30,
] table {
x y
0 8.811469
1 8.41243
2 8.04772
3 7.714381
4 7.411144
5 7.13698
6 6.890557
7 6.670222
8 6.479081
9 6.311938
10 6.164285
};
\addlegendentry{\scriptsize $Q=8$~~~~~};
\end{axis}
\end{tikzpicture}
};
\node at (-0.05,-2.2) {\footnotesize $N$};
\end{tikzpicture}
\caption{Seven-loop VPT estimates of the scaling dimensions $\Delta_Q$ at the three-dimensional Wilson-Fisher fixed point. Symbols distinguish the charges $Q=2,\ldots,8$.\label{fig:phiQ-selected-Q-and-N}}
\end{figure}
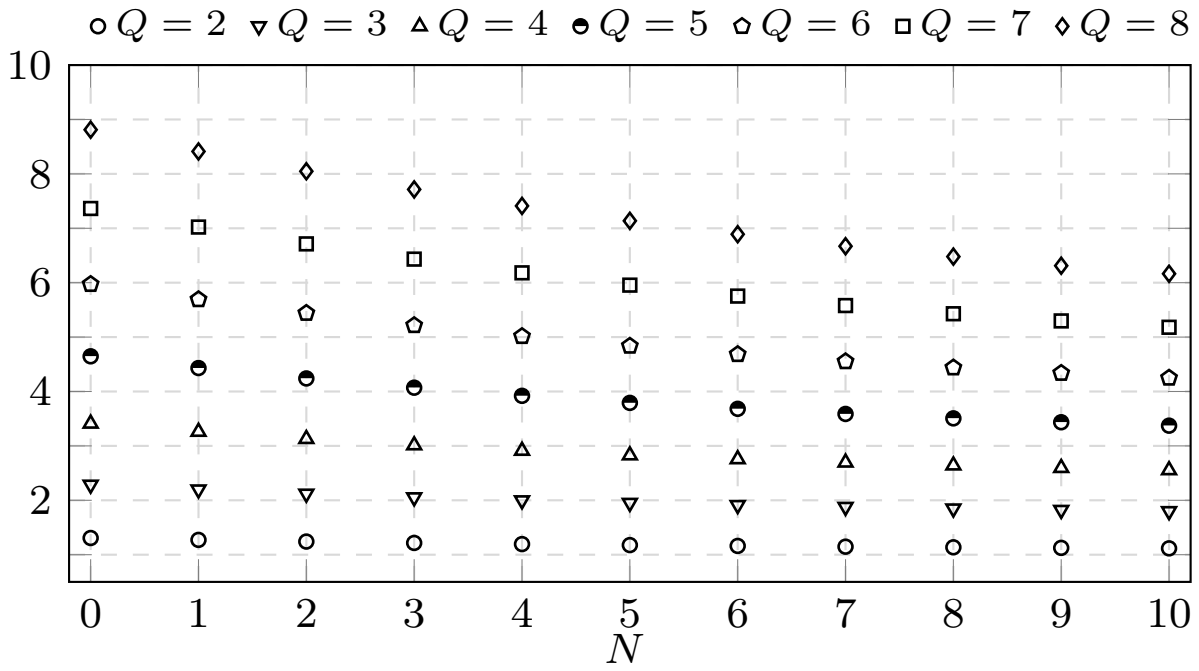

Figure~\ref{fig:critical-exponents-L7} shows the corresponding seven-loop estimates of $\eta$, $\nu$, and $\gamma$. Figure~\ref{fig:phiQ-selected-Q-and-N} shows how $\Delta_Q$ varies with both $N$ and $Q$. At each $N$ shown, $\Delta_Q$ increases with $Q$, so successive harmonics become less relevant. At fixed $Q$, $\Delta_Q$ decreases as $N$ increases.

%

\paragraph{Quadratic anisotropy.}
The RG eigenvalue $y_2=\phi_2/\nu$ measures how rapidly a quadratic anisotropy grows near the isotropic fixed point \cite{Calabrese:2004ca}. Table~\ref{table:y2-comparison} compares our estimates with results from perturbative expansions, Monte Carlo simulations, high-temperature series, and the large-$N$ expansion. The various methods give a similar increase in $y_2$ with $N$. At every $N$ in the table, our central value lies below the six-loop pseudo-$\varepsilon$ estimate. The differences exceed the shifts between our last two VPT orders, illustrating the limits of an uncertainty estimate based on successive orders alone.
\begin{table*}[htb]
\caption{Comparison of estimates of $y_2=\phi_2/\nu$ for selected $N$. The last row gives our seven-loop VPT results.\label{table:y2-comparison}}
\begin{ruledtabular}
\begin{tabular}{lcccccc}  
{Theoretical Method} & $N=1$ & $N=2$ & $N=3$ & $N=4$ & $N=5$ & $N=16$ \\
\colrule \noalign{\vskip 0.5ex}
{Six-loop pseudo-$\varepsilon$ expansion \cite{Calabrese:2004ca} }& 1.733(6) & 1.763(4) & 1.789(3) & 1.811(2) & 1.830(2) & 1.927(4) \\
{Six-loop fixed-dimension expansion (FD) \cite{Calabrese:2002qi} }& - & 1.763(18) & 1.787(30) & 1.80(5) & 1.83(5) & 1.92(6) \\
Five-loop $\varepsilon$ expansion \cite{Calabrese:2002bm} & - & 1.766(6) & 1.790(3) & 1.813(6) & 1.832(8) & - \\
Monte Carlo simulation (MC) \cite{Ballesteros:1996bd} & - & 1.755(3) & 1.787(3) & 1.812(2) & - & - \\
Monte Carlo simulation (MC) \cite{PhysRevLett.87.057004} & - & - & - & - & 1.815(39) & - \\
High-temperature expansion (HT exp.) \cite{PhysRevB.10.2088} & - & 1.750(22) & 1.758(21) & - & - & - \\
$O(1/N)$ expansion \cite{D_J_Wallace_1975} & - & - & 1.640 & 1.730 & 1.784 & 1.932 \\
$O(1/N^2)$ expansion \cite{Gracey:2002qa} & - & - & 1.78(14) & 1.83(6) & 1.88(2) & 1.95(3) \\
This work (Seven-loop) & $1.728(1)$ & $1.758(2)$ & 1.784(3) & 1.805(4) & 1.823(5) & 1.920(4) 
\end{tabular}
\end{ruledtabular}
\end{table*}

For the XY model ($N=2$), the seven-loop estimates of $\phi_2$ and $\nu$ give $\Delta_t=3-\phi_2/\nu=1.24159$ for the traceless quadratic operator. This value is slightly higher than the conformal bootstrap result $1.23629(11)$ \cite{Henriksson:2022rnm}.

\paragraph{Experimental tests.}
Table~\ref{table:experiment-data} groups the measurements by the exponent they probe. At the bicritical point of $\mathrm{GdAlO}_3$, the measured value $\phi_2=1.17(2)$ \cite{PhysRevLett.38.909} agrees with our estimate $\phi_2=1.179(1)$ for $N=2$. Stressed $\mathrm{SrTiO}_3$ probes the third harmonic through the ratio $\delta^\ast=\beta/\phi_3$. Our value $0.5899(2)$ is close to the six-loop estimate $0.58(1)$ \cite{DePrato:2003yd} and is consistent with the measurement $0.62(10)$ \cite{PhysRevLett.38.33}.

The onset of secondary order probes a different combination of exponents. For $N=2$, we obtain $\beta_2=3\nu-\phi_2=0.8321(13)$ and $\beta_3=3\nu-\phi_3=1.4216(17)$. The measured central values of $\beta_2$ fall on both sides of our estimate. For $\beta_3$, every reported central value in Table~\ref{table:experiment-data} exceeds our prediction. The agreement for $\phi_2$ and $\delta^\ast$ thus does not extend to all observables.
\begin{table}[htb]
\caption{Measured crossover and order parameter exponents for the second and third harmonics, together with the ratio $\delta^\ast=\beta/\phi_3$.\label{table:experiment-data}}
\begin{ruledtabular}
\footnotesize
\begin{tabular}{lcc}  
    Physical System & Exponent & Value \\
\colrule \noalign{\vskip 0.5ex}
    $\text{GdAlO}_3$ (bicritical point)\cite{PhysRevLett.38.909} & $\phi_2$ & $1.17(2)$ \\
    Liquid crystal (nematic-smectic-A2) \cite{PhysRevLett.72.376} & $\beta_2$ & $0.76(4)$ \\
    Dysprosium (Dy) compounds\cite{Helgesen1995} & $\beta_2$ & $0.80(10)$ \\
    Holmium (Ho) compounds \cite{Helgesen1995} & $\beta_2$ & $0.95(10)$ \\
    Erbium (Er) compounds \cite{Helgesen1995} & $\beta_2$ & $0.97(10)$ \\
    Thulium (Tm) compounds \cite{Helgesen1995} & $\beta_2$ & $0.90(15)$ \\
    $\text{Rb}_2\text{ZnCl}_4$ crystals\cite{S_R_Andrews_1983,PhysRevB.54.3115} & $\beta_2$ & $1.35(5)$ \\
\colrule \noalign{\vskip 0.5ex}
    Liquid crystal (smectic A to hexatic B) \cite{PhysRevLett.57.98,PhysRevLett.57.1012} & $\beta_3$ & $1.66$ \\
    $\text{Rb}_2\text{ZnCl}_4$ crystals \cite{S_R_Andrews_1983,PhysRevB.54.3115} & $\beta_3$ & $1.80(5)$ \\
    Holmium (Ho) compounds \cite{Helgesen1995} & $\beta_3$ & $1.85(10)$ \\
    Erbium (Er) compounds \cite{Helgesen1995} & $\beta_3$ & $1.8(3)$ \\
    $[111]$-stressed $\text{SrTiO}_3$ \cite{PhysRevLett.38.33} & $\delta^\ast$ & $0.62(10)$
\end{tabular}
\end{ruledtabular}
\end{table}
%

\paragraph{Quartic anisotropy.}
The $Q=4$ operator tests the stability of the isotropic fixed point against a quartic anisotropy \cite{Calabrese:2004ca}. In three dimensions the threshold for relevance is $\Delta_4=3$. At $N=3$, inserting the exponents from Table~\ref{table:sample-data} into $\Delta_4=3-\phi_4/\nu=3.01146$ gives a value just above three. However another treatment of resummation places $\Delta_4$ just below three. These estimates alone cannot resolve the sign of $y_4$. The rank-four operator thus provides a sensitive test of calculations of the charged spectrum \cite{Bednyakov:2022guj,Henriksson:2022rnm}.

\section{\label{sec:conclusion}Conclusion}
We have obtained the seven-loop anomalous dimensions of symmetric traceless operators for general $N$ and $Q$. By exploiting the common UV counterterm of graphs with the same vacuum topology, we can recover poles beyond the reach of a direct calculation with graphical functions. The polynomial gives the large-charge coefficients and the low-charge corrections that enter measurable crossover exponents.

In three dimensions, the quadratic crossover exponent for $N=2$ agrees with experiment. For $y_2$, however, the differences between VPT and the pseudo-$\varepsilon$ expansion exceed the shifts between the last two VPT orders. Quantifying this sensitivity to resummation is particularly important near marginality. At $N=3$, a small shift in $\Delta_4$ can change whether a quartic anisotropy is predicted to grow or decay. Operators with spin or mixing will require additional tensor structures and renormalization conditions.

\begin{acknowledgments}
This work is supported by the Science Challenge Project (No. TZ2025012) and NSAF (No.U2330401). O.S. is supported by DFG grant SCHN 1240/3-1.
\end{acknowledgments}
%


\bibliography{quartic7loopVer1.7}

\begin{thebibliography}{44}%
\makeatletter
\providecommand \@ifxundefined [1]{%
 \@ifx{#1\undefined}
}%
\providecommand \@ifnum [1]{%
 \ifnum #1\expandafter \@firstoftwo
 \else \expandafter \@secondoftwo
 \fi
}%
\providecommand \@ifx [1]{%
 \ifx #1\expandafter \@firstoftwo
 \else \expandafter \@secondoftwo
 \fi
}%
\providecommand \natexlab [1]{#1}%
\providecommand \enquote  [1]{``#1''}%
\providecommand \bibnamefont  [1]{#1}%
\providecommand \bibfnamefont [1]{#1}%
\providecommand \citenamefont [1]{#1}%
\providecommand \href@noop [0]{\@secondoftwo}%
\providecommand \href [0]{\begingroup \@sanitize@url \@href}%
\providecommand \@href[1]{\@@startlink{#1}\@@href}%
\providecommand \@@href[1]{\endgroup#1\@@endlink}%
\providecommand \@sanitize@url [0]{\catcode `\\12\catcode `\$12\catcode
  `\&12\catcode `\#12\catcode `\^12\catcode `\_12\catcode `\%12\relax}%
\providecommand \@@startlink[1]{}%
\providecommand \@@endlink[0]{}%
\providecommand \url  [0]{\begingroup\@sanitize@url \@url }%
\providecommand \@url [1]{\endgroup\@href {#1}{\urlprefix }}%
\providecommand \urlprefix  [0]{URL }%
\providecommand \Eprint [0]{\href }%
\providecommand \doibase [0]{https://doi.org/}%
\providecommand \selectlanguage [0]{\@gobble}%
\providecommand \bibinfo  [0]{\@secondoftwo}%
\providecommand \bibfield  [0]{\@secondoftwo}%
\providecommand \translation [1]{[#1]}%
\providecommand \BibitemOpen [0]{}%
\providecommand \bibitemStop [0]{}%
\providecommand \bibitemNoStop [0]{.\EOS\space}%
\providecommand \EOS [0]{\spacefactor3000\relax}%
\providecommand \BibitemShut  [1]{\csname bibitem#1\endcsname}%
\let\auto@bib@innerbib\@empty
\bibitem [{\citenamefont {Pelissetto}\ and\ \citenamefont
  {Vicari}(2002)}]{Pelissetto:2000ek}%
  \BibitemOpen
  \bibfield  {author} {\bibinfo {author} {\bibfnamefont {A.}~\bibnamefont
  {Pelissetto}}\ and\ \bibinfo {author} {\bibfnamefont {E.}~\bibnamefont
  {Vicari}},\ }\bibfield  {title} {\bibinfo {title} {{Critical phenomena and
  renormalization-group theory}},\ }\href
  {https://doi.org/https://doi.org/10.1016/S0370-1573(02)00219-3} {\bibfield
  {journal} {\bibinfo  {journal} {Phys. Rept.}\ }\textbf {\bibinfo {volume}
  {368}},\ \bibinfo {pages} {549} (\bibinfo {year} {2002})}\BibitemShut
  {NoStop}%
\bibitem [{\citenamefont {Calabrese}\ and\ \citenamefont
  {Parruccini}(2005)}]{Calabrese:2004ca}%
  \BibitemOpen
  \bibfield  {author} {\bibinfo {author} {\bibfnamefont {P.}~\bibnamefont
  {Calabrese}}\ and\ \bibinfo {author} {\bibfnamefont {P.}~\bibnamefont
  {Parruccini}},\ }\bibfield  {title} {\bibinfo {title} {{Harmonic crossover
  exponents in O(n) models with the pseudo-epsilon expansion approach}},\
  }\href {https://doi.org/10.1103/PhysRevB.71.064416} {\bibfield  {journal}
  {\bibinfo  {journal} {Phys. Rev. B}\ }\textbf {\bibinfo {volume} {71}},\
  \bibinfo {pages} {064416} (\bibinfo {year} {2005})},\ \Eprint
  {https://arxiv.org/abs/cond-mat/0411027} {arXiv:cond-mat/0411027}
  \BibitemShut {NoStop}%
\bibitem [{\citenamefont {De~Prato}\ \emph {et~al.}(2003)\citenamefont
  {De~Prato}, \citenamefont {Pelissetto},\ and\ \citenamefont
  {Vicari}}]{DePrato:2003yd}%
  \BibitemOpen
  \bibfield  {author} {\bibinfo {author} {\bibfnamefont {M.}~\bibnamefont
  {De~Prato}}, \bibinfo {author} {\bibfnamefont {A.}~\bibnamefont
  {Pelissetto}},\ and\ \bibinfo {author} {\bibfnamefont {E.}~\bibnamefont
  {Vicari}},\ }\bibfield  {title} {\bibinfo {title} {{Third harmonic exponent
  in three-dimensional N vector models}},\ }\href
  {https://doi.org/10.1103/PhysRevB.68.092403} {\bibfield  {journal} {\bibinfo
  {journal} {Phys. Rev. B}\ }\textbf {\bibinfo {volume} {68}},\ \bibinfo
  {pages} {092403} (\bibinfo {year} {2003})},\ \Eprint
  {https://arxiv.org/abs/cond-mat/0302145} {arXiv:cond-mat/0302145}
  \BibitemShut {NoStop}%
\bibitem [{\citenamefont {Rohrer}\ and\ \citenamefont
  {Gerber}(1977)}]{PhysRevLett.38.909}%
  \BibitemOpen
  \bibfield  {author} {\bibinfo {author} {\bibfnamefont {H.}~\bibnamefont
  {Rohrer}}\ and\ \bibinfo {author} {\bibfnamefont {C.}~\bibnamefont
  {Gerber}},\ }\bibfield  {title} {\bibinfo {title} {Bicritical and
  tetracritical behavior of gdal${\mathrm{o}}_{3}$},\ }\href
  {https://doi.org/10.1103/PhysRevLett.38.909} {\bibfield  {journal} {\bibinfo
  {journal} {Phys. Rev. Lett.}\ }\textbf {\bibinfo {volume} {38}},\ \bibinfo
  {pages} {909} (\bibinfo {year} {1977})}\BibitemShut {NoStop}%
\bibitem [{\citenamefont {Brock}\ \emph {et~al.}(1986)\citenamefont {Brock},
  \citenamefont {Aharony}, \citenamefont {Birgeneau}, \citenamefont
  {Evans-Lutterodt}, \citenamefont {Litster}, \citenamefont {Horn},
  \citenamefont {Stephenson},\ and\ \citenamefont
  {Tajbakhsh}}]{PhysRevLett.57.98}%
  \BibitemOpen
  \bibfield  {author} {\bibinfo {author} {\bibfnamefont {J.~D.}\ \bibnamefont
  {Brock}}, \bibinfo {author} {\bibfnamefont {A.}~\bibnamefont {Aharony}},
  \bibinfo {author} {\bibfnamefont {R.~J.}\ \bibnamefont {Birgeneau}}, \bibinfo
  {author} {\bibfnamefont {K.~W.}\ \bibnamefont {Evans-Lutterodt}}, \bibinfo
  {author} {\bibfnamefont {J.~D.}\ \bibnamefont {Litster}}, \bibinfo {author}
  {\bibfnamefont {P.~M.}\ \bibnamefont {Horn}}, \bibinfo {author}
  {\bibfnamefont {G.~B.}\ \bibnamefont {Stephenson}},\ and\ \bibinfo {author}
  {\bibfnamefont {A.~R.}\ \bibnamefont {Tajbakhsh}},\ }\bibfield  {title}
  {\bibinfo {title} {Orientational and positional order in a tilted hexatic
  liquid-crystal phase},\ }\href {https://doi.org/10.1103/PhysRevLett.57.98}
  {\bibfield  {journal} {\bibinfo  {journal} {Phys. Rev. Lett.}\ }\textbf
  {\bibinfo {volume} {57}},\ \bibinfo {pages} {98} (\bibinfo {year}
  {1986})}\BibitemShut {NoStop}%
\bibitem [{\citenamefont {Aharony}\ \emph {et~al.}(1986)\citenamefont
  {Aharony}, \citenamefont {Birgeneau}, \citenamefont {Brock},\ and\
  \citenamefont {Litster}}]{PhysRevLett.57.1012}%
  \BibitemOpen
  \bibfield  {author} {\bibinfo {author} {\bibfnamefont {A.}~\bibnamefont
  {Aharony}}, \bibinfo {author} {\bibfnamefont {R.~J.}\ \bibnamefont
  {Birgeneau}}, \bibinfo {author} {\bibfnamefont {J.~D.}\ \bibnamefont
  {Brock}},\ and\ \bibinfo {author} {\bibfnamefont {J.~D.}\ \bibnamefont
  {Litster}},\ }\bibfield  {title} {\bibinfo {title} {Multicriticality in
  hexatic liquid crystals},\ }\href
  {https://doi.org/10.1103/PhysRevLett.57.1012} {\bibfield  {journal} {\bibinfo
   {journal} {Phys. Rev. Lett.}\ }\textbf {\bibinfo {volume} {57}},\ \bibinfo
  {pages} {1012} (\bibinfo {year} {1986})}\BibitemShut {NoStop}%
\bibitem [{\citenamefont {Andrews}\ and\ \citenamefont
  {Mashiyama}(1983)}]{S_R_Andrews_1983}%
  \BibitemOpen
  \bibfield  {author} {\bibinfo {author} {\bibfnamefont {S.~R.}\ \bibnamefont
  {Andrews}}\ and\ \bibinfo {author} {\bibfnamefont {H.}~\bibnamefont
  {Mashiyama}},\ }\bibfield  {title} {\bibinfo {title} {X-ray scattering in the
  normal and incommensurate phases of rb2zncl4},\ }\href
  {https://doi.org/10.1088/0022-3719/16/25/007} {\bibfield  {journal} {\bibinfo
   {journal} {Journal of Physics C: Solid State Physics}\ }\textbf {\bibinfo
  {volume} {16}},\ \bibinfo {pages} {4985} (\bibinfo {year}
  {1983})}\BibitemShut {NoStop}%
\bibitem [{\citenamefont {Zinkin}\ \emph {et~al.}(1996)\citenamefont {Zinkin},
  \citenamefont {McMorrow}, \citenamefont {Hill}, \citenamefont {Cowley},
  \citenamefont {Lussier}, \citenamefont {Gibaud}, \citenamefont {Gr{\"u}bel},\
  and\ \citenamefont {Sutter}}]{PhysRevB.54.3115}%
  \BibitemOpen
  \bibfield  {author} {\bibinfo {author} {\bibfnamefont {M.~P.}\ \bibnamefont
  {Zinkin}}, \bibinfo {author} {\bibfnamefont {D.~F.}\ \bibnamefont
  {McMorrow}}, \bibinfo {author} {\bibfnamefont {J.~P.}\ \bibnamefont {Hill}},
  \bibinfo {author} {\bibfnamefont {R.~A.}\ \bibnamefont {Cowley}}, \bibinfo
  {author} {\bibfnamefont {J.-G.}\ \bibnamefont {Lussier}}, \bibinfo {author}
  {\bibfnamefont {A.}~\bibnamefont {Gibaud}}, \bibinfo {author} {\bibfnamefont
  {G.}~\bibnamefont {Gr{\"u}bel}},\ and\ \bibinfo {author} {\bibfnamefont
  {C.}~\bibnamefont {Sutter}},\ }\bibfield  {title} {\bibinfo {title}
  {Synchrotron x-ray-scattering study of the normal-incommensurate phase
  transition in ${\mathrm{rb}}_{2}$${\mathrm{zncl}}_{4}$},\ }\href
  {https://doi.org/10.1103/PhysRevB.54.3115} {\bibfield  {journal} {\bibinfo
  {journal} {Phys. Rev. B}\ }\textbf {\bibinfo {volume} {54}},\ \bibinfo
  {pages} {3115} (\bibinfo {year} {1996})}\BibitemShut {NoStop}%
\bibitem [{\citenamefont {Aharony}\ \emph {et~al.}(1977)\citenamefont
  {Aharony}, \citenamefont {M{\"u}ller},\ and\ \citenamefont
  {Berlinger}}]{PhysRevLett.38.33}%
  \BibitemOpen
  \bibfield  {author} {\bibinfo {author} {\bibfnamefont {A.}~\bibnamefont
  {Aharony}}, \bibinfo {author} {\bibfnamefont {K.~A.}\ \bibnamefont
  {M{\"u}ller}},\ and\ \bibinfo {author} {\bibfnamefont {W.}~\bibnamefont
  {Berlinger}},\ }\bibfield  {title} {\bibinfo {title} {Trigonal-to-tetragonal
  transition in stressed srti${\mathrm{o}}_{3}$: A realization of the
  three-state potts model},\ }\href {https://doi.org/10.1103/PhysRevLett.38.33}
  {\bibfield  {journal} {\bibinfo  {journal} {Phys. Rev. Lett.}\ }\textbf
  {\bibinfo {volume} {38}},\ \bibinfo {pages} {33} (\bibinfo {year}
  {1977})}\BibitemShut {NoStop}%
\bibitem [{\citenamefont {Arias-Tamargo}\ \emph {et~al.}(2019)\citenamefont
  {Arias-Tamargo}, \citenamefont {Rodriguez-Gomez},\ and\ \citenamefont
  {Russo}}]{Arias-Tamargo:2019xld}%
  \BibitemOpen
  \bibfield  {author} {\bibinfo {author} {\bibfnamefont {G.}~\bibnamefont
  {Arias-Tamargo}}, \bibinfo {author} {\bibfnamefont {D.}~\bibnamefont
  {Rodriguez-Gomez}},\ and\ \bibinfo {author} {\bibfnamefont {J.~G.}\
  \bibnamefont {Russo}},\ }\bibfield  {title} {\bibinfo {title} {{The large
  charge limit of scalar field theories and the Wilson-Fisher fixed point at
  $\epsilon=0$}},\ }\href {https://doi.org/10.1007/JHEP10(2019)201} {\bibfield
  {journal} {\bibinfo  {journal} {JHEP}\ }\textbf {\bibinfo {volume} {10}},\
  \bibinfo {pages} {201}},\ \Eprint {https://arxiv.org/abs/1908.11347}
  {arXiv:1908.11347 [hep-th]} \BibitemShut {NoStop}%
\bibitem [{\citenamefont {Badel}\ \emph {et~al.}(2019)\citenamefont {Badel},
  \citenamefont {Cuomo}, \citenamefont {Monin},\ and\ \citenamefont
  {Rattazzi}}]{Badel:2019oxl}%
  \BibitemOpen
  \bibfield  {author} {\bibinfo {author} {\bibfnamefont {G.}~\bibnamefont
  {Badel}}, \bibinfo {author} {\bibfnamefont {G.}~\bibnamefont {Cuomo}},
  \bibinfo {author} {\bibfnamefont {A.}~\bibnamefont {Monin}},\ and\ \bibinfo
  {author} {\bibfnamefont {R.}~\bibnamefont {Rattazzi}},\ }\bibfield  {title}
  {\bibinfo {title} {{The Epsilon Expansion Meets Semiclassics}},\ }\href
  {https://doi.org/10.1007/JHEP11(2019)110} {\bibfield  {journal} {\bibinfo
  {journal} {JHEP}\ }\textbf {\bibinfo {volume} {11}},\ \bibinfo {pages}
  {110}},\ \Eprint {https://arxiv.org/abs/1909.01269} {arXiv:1909.01269
  [hep-th]} \BibitemShut {NoStop}%
\bibitem [{\citenamefont {Antipin}\ \emph {et~al.}(2020)\citenamefont
  {Antipin}, \citenamefont {Bersini}, \citenamefont {Sannino}, \citenamefont
  {Wang},\ and\ \citenamefont {Zhang}}]{Antipin:2020abu}%
  \BibitemOpen
  \bibfield  {author} {\bibinfo {author} {\bibfnamefont {O.}~\bibnamefont
  {Antipin}}, \bibinfo {author} {\bibfnamefont {J.}~\bibnamefont {Bersini}},
  \bibinfo {author} {\bibfnamefont {F.}~\bibnamefont {Sannino}}, \bibinfo
  {author} {\bibfnamefont {Z.-W.}\ \bibnamefont {Wang}},\ and\ \bibinfo
  {author} {\bibfnamefont {C.}~\bibnamefont {Zhang}},\ }\bibfield  {title}
  {\bibinfo {title} {{Charging the $O(N)$ model}},\ }\href
  {https://doi.org/10.1103/PhysRevD.102.045011} {\bibfield  {journal} {\bibinfo
   {journal} {Phys. Rev. D}\ }\textbf {\bibinfo {volume} {102}},\ \bibinfo
  {pages} {045011} (\bibinfo {year} {2020})},\ \Eprint
  {https://arxiv.org/abs/2003.13121} {arXiv:2003.13121 [hep-th]} \BibitemShut
  {NoStop}%
\bibitem [{\citenamefont {Giombi}\ and\ \citenamefont
  {Hyman}(2021)}]{Giombi:2020enj}%
  \BibitemOpen
  \bibfield  {author} {\bibinfo {author} {\bibfnamefont {S.}~\bibnamefont
  {Giombi}}\ and\ \bibinfo {author} {\bibfnamefont {J.}~\bibnamefont {Hyman}},\
  }\bibfield  {title} {\bibinfo {title} {{On the large charge sector in the
  critical O(N) model at large N}},\ }\href
  {https://doi.org/10.1007/JHEP09(2021)184} {\bibfield  {journal} {\bibinfo
  {journal} {JHEP}\ }\textbf {\bibinfo {volume} {09}},\ \bibinfo {pages}
  {184}},\ \Eprint {https://arxiv.org/abs/2011.11622} {arXiv:2011.11622
  [hep-th]} \BibitemShut {NoStop}%
\bibitem [{\citenamefont {Jin}\ and\ \citenamefont {Li}(2022)}]{Jin:2022nqq}%
  \BibitemOpen
  \bibfield  {author} {\bibinfo {author} {\bibfnamefont {Q.}~\bibnamefont
  {Jin}}\ and\ \bibinfo {author} {\bibfnamefont {Y.}~\bibnamefont {Li}},\
  }\bibfield  {title} {\bibinfo {title} {{Five-loop anomalous dimensions of
  \ensuremath{\phi}$^{Q}$ operators in a scalar theory with O(N) symmetry}},\
  }\href {https://doi.org/10.1007/JHEP10(2022)084} {\bibfield  {journal}
  {\bibinfo  {journal} {JHEP}\ }\textbf {\bibinfo {volume} {10}},\ \bibinfo
  {pages} {084}},\ \Eprint {https://arxiv.org/abs/2205.02535} {arXiv:2205.02535
  [hep-th]} \BibitemShut {NoStop}%
\bibitem [{\citenamefont {Bednyakov}\ and\ \citenamefont
  {Pikelner}(2022)}]{Bednyakov:2022guj}%
  \BibitemOpen
  \bibfield  {author} {\bibinfo {author} {\bibfnamefont {A.}~\bibnamefont
  {Bednyakov}}\ and\ \bibinfo {author} {\bibfnamefont {A.}~\bibnamefont
  {Pikelner}},\ }\bibfield  {title} {\bibinfo {title} {{Six-loop anomalous
  dimension of the \ensuremath{\phi}Q operator in the O(N) symmetric model}},\
  }\href {https://doi.org/10.1103/PhysRevD.106.076015} {\bibfield  {journal}
  {\bibinfo  {journal} {Phys. Rev. D}\ }\textbf {\bibinfo {volume} {106}},\
  \bibinfo {pages} {076015} (\bibinfo {year} {2022})},\ \Eprint
  {https://arxiv.org/abs/2208.04612} {arXiv:2208.04612 [hep-th]} \BibitemShut
  {NoStop}%
\bibitem [{\citenamefont {Collins}(1984)}]{Collins_1984}%
  \BibitemOpen
  \bibfield  {author} {\bibinfo {author} {\bibfnamefont {J.~C.}\ \bibnamefont
  {Collins}},\ }\href@noop {} {\emph {\bibinfo {title} {{Renormalization: An
  Introduction to Renormalization, the Renormalization Group and the
  Operator-Product Expansion}}}},\ Cambridge Monographs on Mathematical
  Physics\ (\bibinfo  {publisher} {Cambridge University Press},\ \bibinfo
  {year} {1984})\BibitemShut {NoStop}%
\bibitem [{\citenamefont {Huang}\ \emph {et~al.}(2025)\citenamefont {Huang},
  \citenamefont {Jin},\ and\ \citenamefont {Li}}]{Huang:2024hsn}%
  \BibitemOpen
  \bibfield  {author} {\bibinfo {author} {\bibfnamefont {R.}~\bibnamefont
  {Huang}}, \bibinfo {author} {\bibfnamefont {Q.}~\bibnamefont {Jin}},\ and\
  \bibinfo {author} {\bibfnamefont {Y.}~\bibnamefont {Li}},\ }\bibfield
  {title} {\bibinfo {title} {{From operator product expansion to anomalous
  dimensions}},\ }\href {https://doi.org/10.1007/JHEP06(2025)135} {\bibfield
  {journal} {\bibinfo  {journal} {JHEP}\ }\textbf {\bibinfo {volume} {06}},\
  \bibinfo {pages} {135}},\ \Eprint {https://arxiv.org/abs/2410.03283}
  {arXiv:2410.03283 [hep-th]} \BibitemShut {NoStop}%
\bibitem [{\citenamefont {Huang}\ \emph
  {et~al.}(2026{\natexlab{a}})\citenamefont {Huang}, \citenamefont {Jin},\ and\
  \citenamefont {Li}}]{Huang:2025rdy}%
  \BibitemOpen
  \bibfield  {author} {\bibinfo {author} {\bibfnamefont {R.}~\bibnamefont
  {Huang}}, \bibinfo {author} {\bibfnamefont {Q.}~\bibnamefont {Jin}},\ and\
  \bibinfo {author} {\bibfnamefont {Y.}~\bibnamefont {Li}},\ }\bibfield
  {title} {\bibinfo {title} {{Five-loop anomalous dimensions of cubic scalar
  theory from operator product expansion}},\ }\href
  {https://doi.org/10.1007/JHEP02(2026)158} {\bibfield  {journal} {\bibinfo
  {journal} {JHEP}\ }\textbf {\bibinfo {volume} {02}},\ \bibinfo {pages}
  {158}},\ \Eprint {https://arxiv.org/abs/2508.13620} {arXiv:2508.13620
  [hep-th]} \BibitemShut {NoStop}%
\bibitem [{\citenamefont {Huang}\ \emph
  {et~al.}(2026{\natexlab{b}})\citenamefont {Huang}, \citenamefont {Jin},\ and\
  \citenamefont {Li}}]{Huang:2026jnx}%
  \BibitemOpen
  \bibfield  {author} {\bibinfo {author} {\bibfnamefont {R.}~\bibnamefont
  {Huang}}, \bibinfo {author} {\bibfnamefont {Q.}~\bibnamefont {Jin}},\ and\
  \bibinfo {author} {\bibfnamefont {Y.}~\bibnamefont {Li}},\ }\bibfield
  {title} {\bibinfo {title} {{Four-loop Anomalous Dimensions of Scalar-QED
  Theory from Operator Product Expansion}},\ }\href@noop {} {\  (\bibinfo
  {year} {2026}{\natexlab{b}})},\ \Eprint {https://arxiv.org/abs/2604.13464}
  {arXiv:2604.13464 [hep-th]} \BibitemShut {NoStop}%
\bibitem [{\citenamefont {Schnetz}(2014)}]{Schnetz:2013hqa}%
  \BibitemOpen
  \bibfield  {author} {\bibinfo {author} {\bibfnamefont {O.}~\bibnamefont
  {Schnetz}},\ }\bibfield  {title} {\bibinfo {title} {{Graphical functions and
  single-valued multiple polylogarithms}},\ }\href
  {https://doi.org/10.4310/CNTP.2014.v8.n4.a1} {\bibfield  {journal} {\bibinfo
  {journal} {Commun. Num. Theor. Phys.}\ }\textbf {\bibinfo {volume} {08}},\
  \bibinfo {pages} {589} (\bibinfo {year} {2014})},\ \Eprint
  {https://arxiv.org/abs/1302.6445} {arXiv:1302.6445 [math.NT]} \BibitemShut
  {NoStop}%
\bibitem [{\citenamefont {Golz}\ \emph {et~al.}(2017)\citenamefont {Golz},
  \citenamefont {Panzer},\ and\ \citenamefont {Schnetz}}]{Golz:2015rea}%
  \BibitemOpen
  \bibfield  {author} {\bibinfo {author} {\bibfnamefont {M.}~\bibnamefont
  {Golz}}, \bibinfo {author} {\bibfnamefont {E.}~\bibnamefont {Panzer}},\ and\
  \bibinfo {author} {\bibfnamefont {O.}~\bibnamefont {Schnetz}},\ }\bibfield
  {title} {\bibinfo {title} {{Graphical functions in parametric space}},\
  }\href {https://doi.org/10.1007/s11005-016-0935-6} {\bibfield  {journal}
  {\bibinfo  {journal} {Lett. Math. Phys.}\ }\textbf {\bibinfo {volume}
  {107}},\ \bibinfo {pages} {1177} (\bibinfo {year} {2017})},\ \Eprint
  {https://arxiv.org/abs/1509.07296} {arXiv:1509.07296 [math-ph]} \BibitemShut
  {NoStop}%
\bibitem [{\citenamefont {Panzer}\ and\ \citenamefont
  {Schnetz}(2017)}]{Panzer:2016snt}%
  \BibitemOpen
  \bibfield  {author} {\bibinfo {author} {\bibfnamefont {E.}~\bibnamefont
  {Panzer}}\ and\ \bibinfo {author} {\bibfnamefont {O.}~\bibnamefont
  {Schnetz}},\ }\bibfield  {title} {\bibinfo {title} {{The Galois coaction on
  $\phi^4$ periods}},\ }\href {https://doi.org/10.4310/CNTP.2017.v11.n3.a3}
  {\bibfield  {journal} {\bibinfo  {journal} {Commun. Num. Theor. Phys.}\
  }\textbf {\bibinfo {volume} {11}},\ \bibinfo {pages} {657} (\bibinfo {year}
  {2017})},\ \Eprint {https://arxiv.org/abs/1603.04289} {arXiv:1603.04289
  [hep-th]} \BibitemShut {NoStop}%
\bibitem [{\citenamefont {Schnetz}(2018)}]{Schnetz:2016fhy}%
  \BibitemOpen
  \bibfield  {author} {\bibinfo {author} {\bibfnamefont {O.}~\bibnamefont
  {Schnetz}},\ }\bibfield  {title} {\bibinfo {title} {{Numbers and Functions in
  Quantum Field Theory}},\ }\href {https://doi.org/10.1103/PhysRevD.97.085018}
  {\bibfield  {journal} {\bibinfo  {journal} {Phys. Rev. D}\ }\textbf {\bibinfo
  {volume} {97}},\ \bibinfo {pages} {085018} (\bibinfo {year} {2018})},\
  \Eprint {https://arxiv.org/abs/1606.08598} {arXiv:1606.08598 [hep-th]}
  \BibitemShut {NoStop}%
\bibitem [{\citenamefont {Borinsky}\ and\ \citenamefont
  {Schnetz}(2022)}]{Borinsky:2021gkd}%
  \BibitemOpen
  \bibfield  {author} {\bibinfo {author} {\bibfnamefont {M.}~\bibnamefont
  {Borinsky}}\ and\ \bibinfo {author} {\bibfnamefont {O.}~\bibnamefont
  {Schnetz}},\ }\bibfield  {title} {\bibinfo {title} {{Graphical functions in
  even dimensions}},\ }\href {https://doi.org/10.4310/CNTP.2022.v16.n3.a3}
  {\bibfield  {journal} {\bibinfo  {journal} {Commun. Num. Theor. Phys.}\
  }\textbf {\bibinfo {volume} {16}},\ \bibinfo {pages} {515} (\bibinfo {year}
  {2022})},\ \Eprint {https://arxiv.org/abs/2105.05015} {arXiv:2105.05015
  [hep-th]} \BibitemShut {NoStop}%
\bibitem [{\citenamefont {Schnetz}(2023)}]{Schnetz:2022nsc}%
  \BibitemOpen
  \bibfield  {author} {\bibinfo {author} {\bibfnamefont {O.}~\bibnamefont
  {Schnetz}},\ }\bibfield  {title} {\bibinfo {title} {{\ensuremath{\phi}4
  theory at seven loops}},\ }\href
  {https://doi.org/10.1103/PhysRevD.107.036002} {\bibfield  {journal} {\bibinfo
   {journal} {Phys. Rev. D}\ }\textbf {\bibinfo {volume} {107}},\ \bibinfo
  {pages} {036002} (\bibinfo {year} {2023})},\ \Eprint
  {https://arxiv.org/abs/2212.03663} {arXiv:2212.03663 [hep-th]} \BibitemShut
  {NoStop}%
\bibitem [{\citenamefont {Schnetz}(2025{\natexlab{a}})}]{Schnetz:2025wtu}%
  \BibitemOpen
  \bibfield  {author} {\bibinfo {author} {\bibfnamefont {O.}~\bibnamefont
  {Schnetz}},\ }\bibfield  {title} {\bibinfo {title} {{{\ensuremath{\phi}}3
  theory at six loops}},\ }\href {https://doi.org/10.1103/sp5q-km2c} {\bibfield
   {journal} {\bibinfo  {journal} {Phys. Rev. D}\ }\textbf {\bibinfo {volume}
  {112}},\ \bibinfo {pages} {016028} (\bibinfo {year} {2025}{\natexlab{a}})},\
  \Eprint {https://arxiv.org/abs/2505.15485} {arXiv:2505.15485 [hep-th]}
  \BibitemShut {NoStop}%
\bibitem [{\citenamefont {Schnetz}(2025{\natexlab{b}})}]{Schnetz:2025opm}%
  \BibitemOpen
  \bibfield  {author} {\bibinfo {author} {\bibfnamefont {O.}~\bibnamefont
  {Schnetz}},\ }\bibfield  {title} {\bibinfo {title} {{Graphical functions with
  spin}},\ }\href {https://doi.org/10.1007/JHEP06(2025)053} {\bibfield
  {journal} {\bibinfo  {journal} {JHEP}\ }\textbf {\bibinfo {volume} {06}},\
  \bibinfo {pages} {053}},\ \Eprint {https://arxiv.org/abs/2504.05850}
  {arXiv:2504.05850 [hep-th]} \BibitemShut {NoStop}%
\bibitem [{\citenamefont {Schnetz}(2025{\natexlab{c}})}]{HP}%
  \BibitemOpen
  \bibfield  {author} {\bibinfo {author} {\bibfnamefont {O.}~\bibnamefont
  {Schnetz}},\ }\href@noop {} {\emph {\bibinfo {title} {{HyperlogProcedures
  {\sl ver.0.8}}}}} (\bibinfo {year} {2025}{\natexlab{c}}),\ \bibinfo {note}
  {maple package available at
  https://github.com/oliverschnetz/HyperlogProcedures}\BibitemShut {NoStop}%
\bibitem [{\citenamefont {Chetyrkin}\ and\ \citenamefont
  {Smirnov}(1984)}]{Chetyrkin:1984xa}%
  \BibitemOpen
  \bibfield  {author} {\bibinfo {author} {\bibfnamefont {K.}~\bibnamefont
  {Chetyrkin}}\ and\ \bibinfo {author} {\bibfnamefont {V.}~\bibnamefont
  {Smirnov}},\ }\bibfield  {title} {\bibinfo {title} {{R*-Operation
  corrected}},\ }\href
  {https://doi.org/https://doi.org/10.1016/0370-2693(84)91291-7} {\bibfield
  {journal} {\bibinfo  {journal} {Physics Letters B}\ }\textbf {\bibinfo
  {volume} {144}},\ \bibinfo {pages} {419} (\bibinfo {year}
  {1984})}\BibitemShut {NoStop}%
\bibitem [{\citenamefont {Larin}\ and\ \citenamefont {van
  Nieuwenhuizen}(2002)}]{Larin:2002sc}%
  \BibitemOpen
  \bibfield  {author} {\bibinfo {author} {\bibfnamefont {S.}~\bibnamefont
  {Larin}}\ and\ \bibinfo {author} {\bibfnamefont {P.}~\bibnamefont {van
  Nieuwenhuizen}},\ }\bibfield  {title} {\bibinfo {title} {{The Infrared R*
  operation}},\ }\href@noop {} {\  (\bibinfo {year} {2002})},\ \Eprint
  {https://arxiv.org/abs/hep-th/0212315} {arXiv:hep-th/0212315} \BibitemShut
  {NoStop}%
\bibitem [{\citenamefont {Panzer}(2015)}]{Panzer:2014caa}%
  \BibitemOpen
  \bibfield  {author} {\bibinfo {author} {\bibfnamefont {E.}~\bibnamefont
  {Panzer}},\ }\bibfield  {title} {\bibinfo {title} {{Algorithms for the
  symbolic integration of hyperlogarithms with applications to Feynman
  integrals}},\ }\href {https://doi.org/10.1016/j.cpc.2014.10.019} {\bibfield
  {journal} {\bibinfo  {journal} {Comput. Phys. Commun.}\ }\textbf {\bibinfo
  {volume} {188}},\ \bibinfo {pages} {148} (\bibinfo {year} {2015})},\ \Eprint
  {https://arxiv.org/abs/1403.3385} {arXiv:1403.3385 [hep-th]} \BibitemShut
  {NoStop}%
\bibitem [{\citenamefont {Schnetz}()}]{singint}%
  \BibitemOpen
  \bibfield  {author} {\bibinfo {author} {\bibfnamefont {O.}~\bibnamefont
  {Schnetz}},\ }\bibfield  {title} {\bibinfo {title} {Singular parametric
  integrals},\ }\href@noop {} {\bibinfo  {journal} {in preparation}\
  }\BibitemShut {NoStop}%
\bibitem [{\citenamefont {Kleinert}\ and\ \citenamefont
  {Schulte-Frohlinde}(2001)}]{Kleinert:2001ax}%
  \BibitemOpen
\bibfield  {journal} {  }\bibfield  {author} {\bibinfo {author} {\bibfnamefont
  {H.}~\bibnamefont {Kleinert}}\ and\ \bibinfo {author} {\bibfnamefont
  {V.}~\bibnamefont {Schulte-Frohlinde}},\ }\href
  {https://doi.org/10.1142/4733} {\emph {\bibinfo {title} {Critical Properties
  of Phi4-Theories}}}\ (\bibinfo  {publisher} {WORLD SCIENTIFIC},\ \bibinfo
  {year} {2001})\ \Eprint
  {https://arxiv.org/abs/https://www.worldscientific.com/doi/pdf/10.1142/4733}
  {https://www.worldscientific.com/doi/pdf/10.1142/4733} \BibitemShut {NoStop}%
\bibitem [{\citenamefont {Calabrese}\ \emph {et~al.}(2002)\citenamefont
  {Calabrese}, \citenamefont {Pelissetto},\ and\ \citenamefont
  {Vicari}}]{Calabrese:2002qi}%
  \BibitemOpen
  \bibfield  {author} {\bibinfo {author} {\bibfnamefont {P.}~\bibnamefont
  {Calabrese}}, \bibinfo {author} {\bibfnamefont {A.}~\bibnamefont
  {Pelissetto}},\ and\ \bibinfo {author} {\bibfnamefont {E.}~\bibnamefont
  {Vicari}},\ }\bibfield  {title} {\bibinfo {title} {{Critical structure
  factors of bilinear fields in O(N) vector models}},\ }\href
  {https://doi.org/10.1103/PhysRevE.65.046115} {\bibfield  {journal} {\bibinfo
  {journal} {Phys. Rev. E}\ }\textbf {\bibinfo {volume} {65}},\ \bibinfo
  {pages} {046115} (\bibinfo {year} {2002})},\ \Eprint
  {https://arxiv.org/abs/cond-mat/0111160} {arXiv:cond-mat/0111160}
  \BibitemShut {NoStop}%
\bibitem [{\citenamefont {Calabrese}\ \emph {et~al.}(2003)\citenamefont
  {Calabrese}, \citenamefont {Pelissetto},\ and\ \citenamefont
  {Vicari}}]{Calabrese:2002bm}%
  \BibitemOpen
  \bibfield  {author} {\bibinfo {author} {\bibfnamefont {P.}~\bibnamefont
  {Calabrese}}, \bibinfo {author} {\bibfnamefont {A.}~\bibnamefont
  {Pelissetto}},\ and\ \bibinfo {author} {\bibfnamefont {E.}~\bibnamefont
  {Vicari}},\ }\bibfield  {title} {\bibinfo {title} {{Multicritical phenomena
  in O(n(1)) + O(n(2)) symmetric theories}},\ }\href
  {https://doi.org/10.1103/PhysRevB.67.054505} {\bibfield  {journal} {\bibinfo
  {journal} {Phys. Rev. B}\ }\textbf {\bibinfo {volume} {67}},\ \bibinfo
  {pages} {054505} (\bibinfo {year} {2003})},\ \Eprint
  {https://arxiv.org/abs/cond-mat/0209580} {arXiv:cond-mat/0209580}
  \BibitemShut {NoStop}%
\bibitem [{\citenamefont {Ballesteros}\ \emph {et~al.}(1996)\citenamefont
  {Ballesteros}, \citenamefont {Fernandez}, \citenamefont {Martin-Mayor},\ and\
  \citenamefont {Munoz~Sudupe}}]{Ballesteros:1996bd}%
  \BibitemOpen
  \bibfield  {author} {\bibinfo {author} {\bibfnamefont {H.~G.}\ \bibnamefont
  {Ballesteros}}, \bibinfo {author} {\bibfnamefont {L.~A.}\ \bibnamefont
  {Fernandez}}, \bibinfo {author} {\bibfnamefont {V.}~\bibnamefont
  {Martin-Mayor}},\ and\ \bibinfo {author} {\bibfnamefont {A.}~\bibnamefont
  {Munoz~Sudupe}},\ }\bibfield  {title} {\bibinfo {title} {{Finite size effects
  on measures of critical exponents in d = 3 O(N) models}},\ }\href
  {https://doi.org/10.1016/0370-2693(96)00984-7} {\bibfield  {journal}
  {\bibinfo  {journal} {Phys. Lett. B}\ }\textbf {\bibinfo {volume} {387}},\
  \bibinfo {pages} {125} (\bibinfo {year} {1996})},\ \Eprint
  {https://arxiv.org/abs/cond-mat/9606203} {arXiv:cond-mat/9606203}
  \BibitemShut {NoStop}%
\bibitem [{\citenamefont {Hu}(2001)}]{PhysRevLett.87.057004}%
  \BibitemOpen
  \bibfield  {author} {\bibinfo {author} {\bibfnamefont {X.}~\bibnamefont
  {Hu}},\ }\bibfield  {title} {\bibinfo {title} {Bicritical and tetracritical
  phenomena and scaling properties of the so(5) theory},\ }\href
  {https://doi.org/10.1103/PhysRevLett.87.057004} {\bibfield  {journal}
  {\bibinfo  {journal} {Phys. Rev. Lett.}\ }\textbf {\bibinfo {volume} {87}},\
  \bibinfo {pages} {057004} (\bibinfo {year} {2001})}\BibitemShut {NoStop}%
\bibitem [{\citenamefont {Pfeuty}\ \emph {et~al.}(1974)\citenamefont {Pfeuty},
  \citenamefont {Jasnow},\ and\ \citenamefont {Fisher}}]{PhysRevB.10.2088}%
  \BibitemOpen
  \bibfield  {author} {\bibinfo {author} {\bibfnamefont {P.}~\bibnamefont
  {Pfeuty}}, \bibinfo {author} {\bibfnamefont {D.}~\bibnamefont {Jasnow}},\
  and\ \bibinfo {author} {\bibfnamefont {M.~E.}\ \bibnamefont {Fisher}},\
  }\bibfield  {title} {\bibinfo {title} {Crossover scaling functions for
  exchange anisotropy},\ }\href {https://doi.org/10.1103/PhysRevB.10.2088}
  {\bibfield  {journal} {\bibinfo  {journal} {Phys. Rev. B}\ }\textbf {\bibinfo
  {volume} {10}},\ \bibinfo {pages} {2088} (\bibinfo {year}
  {1974})}\BibitemShut {NoStop}%
\bibitem [{\citenamefont {Wallace}\ and\ \citenamefont
  {Zia}(1975)}]{D_J_Wallace_1975}%
  \BibitemOpen
  \bibfield  {author} {\bibinfo {author} {\bibfnamefont {D.~J.}\ \bibnamefont
  {Wallace}}\ and\ \bibinfo {author} {\bibfnamefont {R.~K.~P.}\ \bibnamefont
  {Zia}},\ }\bibfield  {title} {\bibinfo {title} {Harmonic perturbations of
  generalized heisenberg spin systems},\ }\href
  {https://doi.org/10.1088/0022-3719/8/6/014} {\bibfield  {journal} {\bibinfo
  {journal} {Journal of Physics C: Solid State Physics}\ }\textbf {\bibinfo
  {volume} {8}},\ \bibinfo {pages} {839} (\bibinfo {year} {1975})}\BibitemShut
  {NoStop}%
\bibitem [{\citenamefont {Gracey}(2002)}]{Gracey:2002qa}%
  \BibitemOpen
  \bibfield  {author} {\bibinfo {author} {\bibfnamefont {J.~A.}\ \bibnamefont
  {Gracey}},\ }\bibfield  {title} {\bibinfo {title} {{Crossover exponent in
  O(N) phi**4 theory at O(1 / N**2)}},\ }\href
  {https://doi.org/10.1103/PhysRevE.66.027102} {\bibfield  {journal} {\bibinfo
  {journal} {Phys. Rev. E}\ }\textbf {\bibinfo {volume} {66}},\ \bibinfo
  {pages} {027102} (\bibinfo {year} {2002})},\ \Eprint
  {https://arxiv.org/abs/cond-mat/0206098} {arXiv:cond-mat/0206098}
  \BibitemShut {NoStop}%
\bibitem [{\citenamefont {Henriksson}(2023)}]{Henriksson:2022rnm}%
  \BibitemOpen
  \bibfield  {author} {\bibinfo {author} {\bibfnamefont {J.}~\bibnamefont
  {Henriksson}},\ }\bibfield  {title} {\bibinfo {title} {{The critical O(N)
  CFT: Methods and conformal data}},\ }\href
  {https://doi.org/10.1016/j.physrep.2022.12.002} {\bibfield  {journal}
  {\bibinfo  {journal} {Phys. Rept.}\ }\textbf {\bibinfo {volume} {1002}},\
  \bibinfo {pages} {1} (\bibinfo {year} {2023})},\ \Eprint
  {https://arxiv.org/abs/2201.09520} {arXiv:2201.09520 [hep-th]} \BibitemShut
  {NoStop}%
\bibitem [{\citenamefont {Wu}\ \emph {et~al.}(1994)\citenamefont {Wu},
  \citenamefont {Young}, \citenamefont {Shao}, \citenamefont {Garland},
  \citenamefont {Birgeneau},\ and\ \citenamefont
  {Heppke}}]{PhysRevLett.72.376}%
  \BibitemOpen
  \bibfield  {author} {\bibinfo {author} {\bibfnamefont {L.}~\bibnamefont
  {Wu}}, \bibinfo {author} {\bibfnamefont {M.~J.}\ \bibnamefont {Young}},
  \bibinfo {author} {\bibfnamefont {Y.}~\bibnamefont {Shao}}, \bibinfo {author}
  {\bibfnamefont {C.~W.}\ \bibnamefont {Garland}}, \bibinfo {author}
  {\bibfnamefont {R.~J.}\ \bibnamefont {Birgeneau}},\ and\ \bibinfo {author}
  {\bibfnamefont {G.}~\bibnamefont {Heppke}},\ }\bibfield  {title} {\bibinfo
  {title} {Critical behavior of the second harmonic in a density wave system},\
  }\href {https://doi.org/10.1103/PhysRevLett.72.376} {\bibfield  {journal}
  {\bibinfo  {journal} {Phys. Rev. Lett.}\ }\textbf {\bibinfo {volume} {72}},\
  \bibinfo {pages} {376} (\bibinfo {year} {1994})}\BibitemShut {NoStop}%
\bibitem [{\citenamefont {Helgesen}\ \emph {et~al.}(1995)\citenamefont
  {Helgesen}, \citenamefont {Hill}, \citenamefont {Thurston},\ and\
  \citenamefont {Gibbs}}]{Helgesen1995}%
  \BibitemOpen
  \bibfield  {author} {\bibinfo {author} {\bibfnamefont {G.}~\bibnamefont
  {Helgesen}}, \bibinfo {author} {\bibfnamefont {J.~P.}\ \bibnamefont {Hill}},
  \bibinfo {author} {\bibfnamefont {T.~R.}\ \bibnamefont {Thurston}},\ and\
  \bibinfo {author} {\bibfnamefont {D.}~\bibnamefont {Gibbs}},\ }\bibfield
  {title} {\bibinfo {title} {X-ray-scattering study of higher harmonic
  satellites near the antiferromagnetic phase transitions in rare-earth
  metals},\ }\href {https://doi.org/10.1103/PhysRevB.52.9446} {\bibfield
  {journal} {\bibinfo  {journal} {Phys. Rev. B}\ }\textbf {\bibinfo {volume}
  {52}},\ \bibinfo {pages} {9446} (\bibinfo {year} {1995})}\BibitemShut
  {NoStop}%
\bibitem [{\citenamefont {Broadhurst}(2014)}]{Broadhurst:2014jda}%
  \BibitemOpen
  \bibfield  {author} {\bibinfo {author} {\bibfnamefont {D.}~\bibnamefont
  {Broadhurst}},\ }\bibfield  {title} {\bibinfo {title} {{Multiple Deligne
  values: a data mine with empirically tamed denominators}},\ }\href@noop {} {\
   (\bibinfo {year} {2014})},\ \Eprint {https://arxiv.org/abs/1409.7204}
  {arXiv:1409.7204 [hep-th]} \BibitemShut {NoStop}%
\end{thebibliography}%


\clearpage
\onecolumngrid

\appendix*

\section{Supplemental Materials}

\subsection*{From anomalous dimensions to critical exponents}

At the Wilson-Fisher fixed point $g^\ast$, the field and mass anomalous dimensions determine the exponents $\eta=2\gamma_\phi(g^\ast)$ and $\nu^{-1}=2-\gamma_m(g^\ast)$. The specific heat exponent $\alpha$, the magnetization exponent $\beta$, and the susceptibility exponent $\gamma$ then follow from the scaling relations
\begin{equation}
\alpha = 2-d\nu~~~,~~~\beta = {\nu(d-2+\eta)}{/2}~~~,~~~\gamma = \nu(2-\eta)~.
\end{equation}
For a symmetric traceless operator of rank-$Q$, substituting the scaling dimension $\Delta_Q$ into $\phi_Q=\nu(d-\Delta_Q)$ gives
\begin{equation}
\phi_Q = \nu\left(d-\frac{Q(d-2)}{2}-\gamma_{\phi^Q}-\frac{Q}{2}\,\eta\right)~.
\end{equation}
Here $Q\eta/2$ comes from the fields and $\gamma_{\phi^Q}$ from the composite insertion. For $Q=2$, the traceless tensor describes an anisotropy, while the singlet mass operator determines $\nu$.

For a tensor component $\widehat{O}^Q$, the connected susceptibility is $\chi_{\widehat{O}^{Q}}:=\sum_{x}\langle\widehat{O}^{Q}(0)~\widehat{O}^{Q}(x)\rangle_{c}$. The order parameter and the singular part of the susceptibility scale with reduced temperature $t$ as $\langle \widehat{O}^{Q}\rangle ~\sim~ |t|^{\beta_Q}$ and $\chi_{\widehat{O}^{Q}}~\sim~ |t|^{-\gamma_Q}$, where the exponents are related to $\phi_Q$ and $\alpha$ by
\begin{equation}
\beta_Q = 2-\alpha-\phi_Q~~~,~~~\gamma_Q = -2+\alpha+2\phi_Q~.
\end{equation}
Thus $\beta_Q=\nu\Delta_Q$ and $\beta_Q+\gamma_Q=\phi_Q$, linking secondary order to crossover.

\subsection*{Numerical estimates in three dimensions}
Table~\ref{table:sample-data} gives seven-loop VPT estimates. At $N=0$ and $1$, the higher harmonics refer to analytic continuation in $N$. The scaling relations hold for the exact exponents. At finite order, resumming a combination such as $\nu(2-\eta)$ can give a different result from combining separately resummed values of $\nu$ and $\eta$.
\begin{table*}[htb]
\caption{Seven-loop VPT estimates of critical and crossover exponents in three dimensions.\label{table:sample-data}}
\begin{ruledtabular}
\begin{tabular}{ccccccccc}  
$N$ & $\alpha$ & $\beta$ & $\nu$ & $\eta$ & $\gamma$ & $\phi_2$ & $\phi_3$ & $\phi_4$ \\
\colrule \noalign{\vskip 0.5ex}
0 & 0.23198 & 0.303525 & 0.58934 & 0.03005 & 1.16012 & 0.997858 & 0.420582 & -0.241725 \\ 
1 & 0.107057 & 0.326529 & 0.630981 & 0.03499 & 1.23521 & 1.09031 & 0.505855 & -0.164034 \\ 
2 & -0.01065 & 0.347436 & 0.670217 & 0.036786 & 1.30571 & 1.17852 & 0.589006 & -0.085519 \\ 
3 & -0.119921 & 0.366302 & 0.70664 & 0.036743 & 1.37092 & 1.26053 & 0.668313 & -0.0081 \\ 
4 & -0.219785 & 0.383156 & 0.739928 & 0.035658 & 1.43042 & 1.33574 & 0.740929 & 0.065947 \\ 
5 & -0.309695 & 0.398047 & 0.769898 & 0.034026 & 1.48406 & 1.40384 & 0.806868 & 0.133235 \\ 
6 & -0.389577 & 0.411069 & 0.796526 & 0.032154 & 1.53194 & 1.46481 & 0.866414 & 0.194636 \\ 
7 & -0.459784 & 0.422356 & 0.819928 & 0.030227 & 1.57436 & 1.5189 & 0.919875 & 0.250616 \\ 
8 & -0.520981 & 0.432076 & 0.840327 & 0.028351 & 1.61174 & 1.56653 & 0.967645 & 0.301539 \\ 
9 & -0.57402 & 0.440406 & 0.858007 & 0.02658 & 1.64459 & 1.60827 & 1.01018 & 0.347762 \\ 
10 & -0.619827 & 0.447526 & 0.873276 & 0.024937 & 1.67344 & 1.64475 & 1.04798 & 0.389652 \\ 
11 & -0.65932 & 0.453603 & 0.88644 & 0.023427 & 1.69877 & 1.67658 & 1.08155 & 0.427583 \\ 
12 & -0.693359 & 0.45879 & 0.897786 & 0.022047 & 1.72107 & 1.70437 & 1.11138 & 0.461927 \\ 
13 & -0.722721 & 0.463219 & 0.907574 & 0.020787 & 1.74073 & 1.72864 & 1.13789 & 0.49304 \\ 
14 & -0.748086 & 0.467009 & 0.916029 & 0.019637 & 1.75812 & 1.74989 & 1.16152 & 0.521256 \\ 
15 & -0.770048 & 0.470257 & 0.923349 & 0.018589 & 1.77356 & 1.76854 & 1.18262 & 0.546883 \\ 
16 & -0.789112 & 0.473048 & 0.929704 & 0.017631 & 1.78731 & 1.78494 & 1.2015 & 0.570199 \\ 
17 & -0.805708 & 0.475453 & 0.935236 & 0.016755 & 1.7996 & 1.79942 & 1.21845 & 0.591456 \\ 
18 & -0.8202 & 0.477531 & 0.940067 & 0.015952 & 1.81062 & 1.81224 & 1.23371 & 0.610878 \\ 
19 & -0.832898 & 0.479333 & 0.944299 & 0.015215 & 1.82055 & 1.82363 & 1.24748 & 0.628663 \\ 
20 & -0.844061 & 0.4809 & 0.94802 & 0.014536 & 1.82952 & 1.83378 & 1.25996 & 0.644987 \\ 
1000 & -0.996718 & 0.499607 & 0.998906 & 0.000309 & 1.99738 & 1.99641 & 1.49462 & 0.991741 \\ 
5000 & -0.999357 & 0.499924 & 0.999786 & 0.000062 & 1.99928 & 1.99929 & 1.49893 & 0.998348
\end{tabular}
\end{ruledtabular}
\end{table*}
%

\subsection*{Seven-loop contribution to the anomalous dimension at general charge}

We give the complete seven-loop contribution to $\gamma_{\phi^Q}$ for general charge $Q$ and number of field components $N$. The ancillary file for the arXiv preprint contains the same expression in digital form. In terms of the renormalized coupling $g$, the contribution is
\begin{equation}
\gamma_{\phi^Q}^{\mbox{\tiny 7-loop}} = g^{7} \sum_{i=1}^{8} f_8^{[i]}Q^i~, 
\end{equation}
where the coefficients $f_8^{[i]}$ are polynomials in $N$. We list the coefficients in descending powers of $Q$ and use the conventions of Refs.~\cite{Panzer:2016snt,Broadhurst:2014jda} for the multiple zeta values and the Feynman period $\mathbf{P}_{7,11}$.
\allowdisplaybreaks[4]
{\footnotesize
\setlength{\jot}{2.2pt}
\begin{align}
f_8^{[8]} =& 12288~,   \notag \\
f_8^{[7]} =& 2\bigl( -88792 +429N +19620\zeta_{3} +2574N\zeta_{3} +20248\zeta_{5} +1320N\zeta_{5} +23156\zeta_{7} \notag\\
&\qquad +630N\zeta_{7} +23688\zeta_{9} +252N\zeta_{9} +16764\zeta_{11} +66N\zeta_{11}\bigr)~,   \notag \\
f_8^{[6]} =& \tfrac{1}{20790}\bigl(23209290720 -175571550N -6652800N^{2} -7356888\pi^{4} -1806651N\pi^{4} -110880N^{2}\pi^{4} -1268080\pi^{6} \notag\\
&\qquad -228910N\pi^{6} -8800N^{2}\pi^{6} -198352\pi^{8} -29106N\pi^{8} -539N^{2}\pi^{8} -21168\pi^{10} -2814N\pi^{10} -21N^{2}\pi^{10} -7994046060\zeta_{3} \notag\\
&\qquad -1076818050N\zeta_{3} +19958400N^{2}\zeta_{3} +1864447200\zeta_{3}^{2} +202868820N\zeta_{3}^{2} +14636160N^{2}\zeta_{3}^{2} -520248960\zeta_{3}^{3} +4656960N\zeta_{3}^{3} \notag\\
&\qquad -5908226940\zeta_{5} -44178750N\zeta_{5} +16632000N^{2}\zeta_{5} +561995280\zeta_{5}^{2} +8440740N\zeta_{5}^{2} +1642410N^{2}\zeta_{5}^{2} -9228639420\zeta_{7} \notag\\
&\qquad +604968210N\zeta_{7} +10187100N^{2}\zeta_{7} +1014685980\zeta_{9} +1187360790N\zeta_{9} +3929310N^{2}\zeta_{9} +44212672350\zeta_{11} \notag\\
&\qquad +2000084625N\zeta_{11} +1050809760(\zeta_{3}\zeta_{5} +\tfrac{1}{5}\zeta_{5,3}) +212889600N(\zeta_{3}\zeta_{5} +\tfrac{1}{5}\zeta_{5,3}) +12058200N^{2}(\zeta_{3}\zeta_{5} +\tfrac{1}{5}\zeta_{5,3}) -210161952\zeta_{5,3} \notag\\
&\qquad -42577920N\zeta_{5,3} -2411640N^{2}\zeta_{5,3} +1751016960( -\tfrac{3}{14}\zeta_{5}^{2} -\tfrac{1}{14}\zeta_{7,3}) +123409440N( -\tfrac{3}{14}\zeta_{5}^{2} -\tfrac{1}{14}\zeta_{7,3}) +3492720N^{2}( \notag\\
&\qquad -\tfrac{3}{14}\zeta_{5}^{2} -\tfrac{1}{14}\zeta_{7,3}) +1751016960(\tfrac{3}{14}\zeta_{5}^{2} +\zeta_{3}\zeta_{7} +\tfrac{1}{14}\zeta_{7,3}) +123409440N(\tfrac{3}{14}\zeta_{5}^{2} +\zeta_{3}\zeta_{7} +\tfrac{1}{14}\zeta_{7,3}) +3492720N^{2}(\tfrac{3}{14}\zeta_{5}^{2} +\zeta_{3}\zeta_{7} \notag\\
&\qquad +\tfrac{1}{14}\zeta_{7,3}) +2957169600(\tfrac{1}{1890}\pi^{6}\zeta_{5} -\tfrac{1}{150}\pi^{4}\zeta_{7} -\tfrac{3}{2}\pi^{2}\zeta_{9} -\tfrac{1}{5}\zeta_{5,3,3}) +118087200N(\tfrac{1}{1890}\pi^{6}\zeta_{5} -\tfrac{1}{150}\pi^{4}\zeta_{7} -\tfrac{3}{2}\pi^{2}\zeta_{9} -\tfrac{1}{5}\zeta_{5,3,3}) \notag\\
&\qquad +247816800(\tfrac{1}{1890}\pi^{6}\zeta_{5} +\tfrac{1}{2}\zeta_{3}^{2}\zeta_{5} -\tfrac{1}{150}\pi^{4}\zeta_{7} -\tfrac{3}{2}\pi^{2}\zeta_{9} +\tfrac{1}{5}\zeta_{3}\zeta_{5,3} -\tfrac{1}{5}\zeta_{5,3,3}) +35758800N(\tfrac{1}{1890}\pi^{6}\zeta_{5} +\tfrac{1}{2}\zeta_{3}^{2}\zeta_{5} -\tfrac{1}{150}\pi^{4}\zeta_{7} \notag\\
&\qquad -\tfrac{3}{2}\pi^{2}\zeta_{9} +\tfrac{1}{5}\zeta_{3}\zeta_{5,3} -\tfrac{1}{5}\zeta_{5,3,3}) +247816800( -\tfrac{1}{945}\pi^{6}\zeta_{5} +\tfrac{1}{75}\pi^{4}\zeta_{7} +3\pi^{2}\zeta_{9} -\tfrac{1}{5}\zeta_{3}\zeta_{5,3} +\tfrac{2}{5}\zeta_{5,3,3}) +35758800N( -\tfrac{1}{945}\pi^{6}\zeta_{5} \notag\\
&\qquad +\tfrac{1}{75}\pi^{4}\zeta_{7} +3\pi^{2}\zeta_{9} -\tfrac{1}{5}\zeta_{3}\zeta_{5,3} +\tfrac{2}{5}\zeta_{5,3,3})\bigr)~,   \notag  \\
f_8^{[5]}=&  \tfrac{1}{523908000}\bigl( \notag\\
&\qquad -2048423697936000 +22286653389000N +1700146948500N^{2} +11002068000N^{3} +1294821158400\pi^{4} \notag\\
&\qquad +304093666800N\pi^{4} +12783355200N^{2}\pi^{4} -550103400N^{3}\pi^{4} +121657536000\pi^{6} +3606372000N\pi^{6} -1822590000N^{2}\pi^{6} \notag\\
&\qquad -69300000N^{3}\pi^{6} +57476422080\pi^{8} -6964968780N\pi^{8} -711701298N^{2}\pi^{8} -4753980N^{3}\pi^{8} -10706084800\pi^{10} \notag\\
&\qquad -1431207600N\pi^{10} -67465400N^{2}\pi^{10} +871362737784000\zeta_{3} +129490673004000N\zeta_{3} -3808287252000N^{2}\zeta_{3} \notag\\
&\qquad -33006204000N^{3}\zeta_{3} +165415219200\pi^{4}\zeta_{3} -28780012800N\pi^{4}\zeta_{3} -11071922400N^{2}\pi^{4}\zeta_{3} -611226000N^{3}\pi^{4}\zeta_{3} \notag\\
&\qquad -51049152000\pi^{6}\zeta_{3} -10860696000N\pi^{6}\zeta_{3} -814968000N^{2}\pi^{6}\zeta_{3} -31878000N^{3}\pi^{6}\zeta_{3} +63435778560\pi^{8}\zeta_{3} \notag\\
&\qquad +3843189504N\pi^{8}\zeta_{3} -678362365296000\zeta_{3}^{2} -37236237192000N\zeta_{3}^{2} -2567149200000N^{2}\zeta_{3}^{2} +91683900000N^{3}\zeta_{3}^{2} \notag\\
&\qquad -285005952000\pi^{4}\zeta_{3}^{2} -54067305600N\pi^{4}\zeta_{3}^{2} -2305195200N^{2}\pi^{4}\zeta_{3}^{2} +376008073056000\zeta_{3}^{3} +17731142352000N\zeta_{3}^{3} \notag\\
&\qquad +858161304000N^{2}\zeta_{3}^{3} +13796244000N^{3}\zeta_{3}^{3} +481111003296000\zeta_{5} -853970040000N\zeta_{5} -428556744000N^{2}\zeta_{5} \notag\\
&\qquad +53438616000N^{3}\zeta_{5} -321609657600\pi^{4}\zeta_{5} -68422384800N\pi^{4}\zeta_{5} -5134298400N^{2}\pi^{4}\zeta_{5} -200831400N^{3}\pi^{4}\zeta_{5} \notag\\
&\qquad +633720164616000\zeta_{5}^{2} +37429035336000N\zeta_{5}^{2} -650431782000N^{2}\zeta_{5}^{2} +2477954124954000\zeta_{7} +15085406952000N\zeta_{7} \notag\\
&\qquad +8724836389500N^{2}\zeta_{7} +57367926000N^{3}\zeta_{7} -615024362106000\zeta_{9} -146606922000N\zeta_{9} +14295229987500N^{2}\zeta_{9} \notag\\
&\qquad +17114328000N^{3}\zeta_{9} -64527404107458600\zeta_{11} -3863048781541950N\zeta_{11} -13452015705975N^{2}\zeta_{11} \notag\\
&\qquad -746725024584000(\zeta_{3}\zeta_{5} +\tfrac{1}{5}\zeta_{5,3}) -26754933744000N(\zeta_{3}\zeta_{5} +\tfrac{1}{5}\zeta_{5,3}) -146432286000N^{2}(\zeta_{3}\zeta_{5} +\tfrac{1}{5}\zeta_{5,3}) \notag\\
&\qquad +84349188000N^{3}(\zeta_{3}\zeta_{5} +\tfrac{1}{5}\zeta_{5,3}) -57519021067200\zeta_{5,3} +15252847948800N\zeta_{5,3} +351804222000N^{2}\zeta_{5,3} \notag\\
&\qquad -16869837600N^{3}\zeta_{5,3} -1982517905214000( -\tfrac{3}{14}\zeta_{5}^{2} -\tfrac{1}{14}\zeta_{7,3}) -131310991350000N( -\tfrac{3}{14}\zeta_{5}^{2} -\tfrac{1}{14}\zeta_{7,3}) -480620101500N^{2}( \notag\\
&\qquad -\tfrac{3}{14}\zeta_{5}^{2} -\tfrac{1}{14}\zeta_{7,3}) -461956664862000(\tfrac{3}{14}\zeta_{5}^{2} +\zeta_{3}\zeta_{7} +\tfrac{1}{14}\zeta_{7,3}) -559271790000N(\tfrac{3}{14}\zeta_{5}^{2} +\zeta_{3}\zeta_{7} +\tfrac{1}{14}\zeta_{7,3}) \notag\\
&\qquad +775187374500N^{2}(\tfrac{3}{14}\zeta_{5}^{2} +\zeta_{3}\zeta_{7} +\tfrac{1}{14}\zeta_{7,3}) -1638348332544000(\tfrac{1}{1890}\pi^{6}\zeta_{5} -\tfrac{1}{150}\pi^{4}\zeta_{7} -\tfrac{3}{2}\pi^{2}\zeta_{9} -\tfrac{1}{5}\zeta_{5,3,3}) \notag\\
&\qquad -77831772480000N(\tfrac{1}{1890}\pi^{6}\zeta_{5} -\tfrac{1}{150}\pi^{4}\zeta_{7} -\tfrac{3}{2}\pi^{2}\zeta_{9} -\tfrac{1}{5}\zeta_{5,3,3}) +138311712000N^{2}(\tfrac{1}{1890}\pi^{6}\zeta_{5} -\tfrac{1}{150}\pi^{4}\zeta_{7} -\tfrac{3}{2}\pi^{2}\zeta_{9} -\tfrac{1}{5}\zeta_{5,3,3}) \notag\\
&\qquad +139158347328000(\tfrac{1}{1890}\pi^{6}\zeta_{5} +\tfrac{1}{2}\zeta_{3}^{2}\zeta_{5} -\tfrac{1}{150}\pi^{4}\zeta_{7} -\tfrac{3}{2}\pi^{2}\zeta_{9} +\tfrac{1}{5}\zeta_{3}\zeta_{5,3} -\tfrac{1}{5}\zeta_{5,3,3}) +30805790400000N(\tfrac{1}{1890}\pi^{6}\zeta_{5} +\tfrac{1}{2}\zeta_{3}^{2}\zeta_{5} \notag\\
&\qquad -\tfrac{1}{150}\pi^{4}\zeta_{7} -\tfrac{3}{2}\pi^{2}\zeta_{9} +\tfrac{1}{5}\zeta_{3}\zeta_{5,3} -\tfrac{1}{5}\zeta_{5,3,3}) +1376830224000N^{2}(\tfrac{1}{1890}\pi^{6}\zeta_{5} +\tfrac{1}{2}\zeta_{3}^{2}\zeta_{5} -\tfrac{1}{150}\pi^{4}\zeta_{7} -\tfrac{3}{2}\pi^{2}\zeta_{9} +\tfrac{1}{5}\zeta_{3}\zeta_{5,3} -\tfrac{1}{5}\zeta_{5,3,3}) \notag\\
&\qquad +1379437190208000( -\tfrac{1}{945}\pi^{6}\zeta_{5} +\tfrac{1}{75}\pi^{4}\zeta_{7} +3\pi^{2}\zeta_{9} -\tfrac{1}{5}\zeta_{3}\zeta_{5,3} +\tfrac{2}{5}\zeta_{5,3,3}) +105946771392000N( -\tfrac{1}{945}\pi^{6}\zeta_{5} +\tfrac{1}{75}\pi^{4}\zeta_{7} \notag\\
&\qquad +3\pi^{2}\zeta_{9} -\tfrac{1}{5}\zeta_{3}\zeta_{5,3} +\tfrac{2}{5}\zeta_{5,3,3}) +1376830224000N^{2}( -\tfrac{1}{945}\pi^{6}\zeta_{5} +\tfrac{1}{75}\pi^{4}\zeta_{7} +3\pi^{2}\zeta_{9} -\tfrac{1}{5}\zeta_{3}\zeta_{5,3} +\tfrac{2}{5}\zeta_{5,3,3})\bigr)~,  \notag \\
f_8^{[4]}=&\tfrac{1}{2095632000}\bigl(17183804836968000 -228671871120000N -24096144303000N^{2} \notag\\
&\qquad -454381042500N^{3} -17736311577600\pi^{4} -4456370179800N\pi^{4} -189947211300N^{2}\pi^{4} +8220989700N^{3}\pi^{4} \notag\\
&\qquad +104781600N^{4}\pi^{4} -1056985776000\pi^{6} -130975614000N\pi^{6} -18846828000N^{2}\pi^{6} -1791058500N^{3}\pi^{6} -32571000N^{4}\pi^{6} \notag\\
&\qquad -4099544939952\pi^{8} -324469657512N\pi^{8} -28981722924N^{2}\pi^{8} -1316810880N^{3}\pi^{8} -266805N^{4}\pi^{8} +372846080000\pi^{10} \notag\\
&\qquad +26238443200N\pi^{10} -809150400N^{2}\pi^{10} -62139600N^{3}\pi^{10} +5934829824000\mathbf{P}_{7,11} +980755776000N\mathbf{P}_{7,11} \notag\\
&\qquad +37721376000N^{2}\mathbf{P}_{7,11} -7745299398144000\zeta_{3} -1239570519264000N\zeta_{3} +62360681922000N^{2}\zeta_{3} +1590715665000N^{3}\zeta_{3} \notag\\
&\qquad -12573792000N^{4}\zeta_{3} -24243109228800\pi^{4}\zeta_{3} -3399883502400N\pi^{4}\zeta_{3} +27103507200N^{2}\pi^{4}\zeta_{3} +4016628000N^{3}\pi^{4}\zeta_{3} \notag\\
&\qquad -567567000N^{4}\pi^{4}\zeta_{3} -1421348544000\pi^{6}\zeta_{3} -465230304000N\pi^{6}\zeta_{3} -39750480000N^{2}\pi^{6}\zeta_{3} -604296000N^{3}\pi^{6}\zeta_{3} \notag\\
&\qquad -4272145016832\pi^{8}\zeta_{3} -440901812736N\pi^{8}\zeta_{3} -13613225472N^{2}\pi^{8}\zeta_{3} -162062208N^{3}\pi^{8}\zeta_{3} +20370318423840000\zeta_{3}^{2} \notag\\
&\qquad +1108200064356000N\zeta_{3}^{2} +64315993896000N^{2}\zeta_{3}^{2} -2120910561000N^{3}\zeta_{3}^{2} +4977126000N^{4}\zeta_{3}^{2} +2159339212800\pi^{4}\zeta_{3}^{2} \notag\\
&\qquad -212916211200N\pi^{4}\zeta_{3}^{2} -90531302400N^{2}\pi^{4}\zeta_{3}^{2} -3772137600N^{3}\pi^{4}\zeta_{3}^{2} -10664727131520000\zeta_{3}^{3} -437743994688000N\zeta_{3}^{3} \notag\\
&\qquad -13575504096000N^{2}\zeta_{3}^{3} -516224016000N^{3}\zeta_{3}^{3} -3145359216384000\zeta_{5} +248483452140000N\zeta_{5} +34424946864000N^{2}\zeta_{5} \notag\\
&\qquad -471036951000N^{3}\zeta_{5} +20170458000N^{4}\zeta_{5} +33277518489600\pi^{4}\zeta_{5} +8594745667200N\pi^{4}\zeta_{5} +685027173600N^{2}\pi^{4}\zeta_{5} \notag\\
&\qquad +17411209200N^{3}\pi^{4}\zeta_{5} -37382981727168000\zeta_{5}^{2} -2984693397840000N\zeta_{5}^{2} -45702590472000N^{2}\zeta_{5}^{2} -123642288000N^{3}\zeta_{5}^{2} \notag\\
&\qquad -57786488936946000\zeta_{7} -1019436165594000N\zeta_{7} -35728888387500N^{2}\zeta_{7} +8490256582500N^{3}\zeta_{7} +32744250000N^{4}\zeta_{7} \notag\\
&\qquad +19177168947552000\zeta_{9} +848369929176000N\zeta_{9} +95896847970000N^{2}\zeta_{9} +14063626269000N^{3}\zeta_{9} \notag\\
&\qquad +3598569630326563200\zeta_{11} +362194431931193400N\zeta_{11} +11613252929978700N^{2}\zeta_{11} +177303447020700N^{3}\zeta_{11} \notag\\
&\qquad +48634702367328000(\zeta_{3}\zeta_{5} +\tfrac{1}{5}\zeta_{5,3}) +4588461706752000N(\zeta_{3}\zeta_{5} +\tfrac{1}{5}\zeta_{5,3}) +176335906824000N^{2}(\zeta_{3}\zeta_{5} +\tfrac{1}{5}\zeta_{5,3}) \notag\\
&\qquad +330062040000N^{3}(\zeta_{3}\zeta_{5} +\tfrac{1}{5}\zeta_{5,3}) +5762988000N^{4}(\zeta_{3}\zeta_{5} +\tfrac{1}{5}\zeta_{5,3}) +6145505385465600\zeta_{5,3} +363710345644800N\zeta_{5,3} \notag\\
&\qquad +50545176897600N^{2}\zeta_{5,3} +1546576416000N^{3}\zeta_{5,3} -1152597600N^{4}\zeta_{5,3} +75216046530240000( -\tfrac{3}{14}\zeta_{5}^{2} -\tfrac{1}{14}\zeta_{7,3}) \notag\\
&\qquad +5029565523444000N( -\tfrac{3}{14}\zeta_{5}^{2} -\tfrac{1}{14}\zeta_{7,3}) -29166220314000N^{2}( -\tfrac{3}{14}\zeta_{5}^{2} -\tfrac{1}{14}\zeta_{7,3}) -1505711592000N^{3}( -\tfrac{3}{14}\zeta_{5}^{2} -\tfrac{1}{14}\zeta_{7,3}) \notag\\
&\qquad +17651013766848000(\tfrac{3}{14}\zeta_{5}^{2} +\zeta_{3}\zeta_{7} +\tfrac{1}{14}\zeta_{7,3}) +636898714452000N(\tfrac{3}{14}\zeta_{5}^{2} +\zeta_{3}\zeta_{7} +\tfrac{1}{14}\zeta_{7,3}) -14982982938000N^{2}(\tfrac{3}{14}\zeta_{5}^{2} \notag\\
&\qquad +\zeta_{3}\zeta_{7} +\tfrac{1}{14}\zeta_{7,3}) -176033088000N^{3}(\tfrac{3}{14}\zeta_{5}^{2} +\zeta_{3}\zeta_{7} +\tfrac{1}{14}\zeta_{7,3}) +85815996279552000(\tfrac{1}{1890}\pi^{6}\zeta_{5} -\tfrac{1}{150}\pi^{4}\zeta_{7} -\tfrac{3}{2}\pi^{2}\zeta_{9} -\tfrac{1}{5}\zeta_{5,3,3}) \notag\\
&\qquad +8967661984512000N(\tfrac{1}{1890}\pi^{6}\zeta_{5} -\tfrac{1}{150}\pi^{4}\zeta_{7} -\tfrac{3}{2}\pi^{2}\zeta_{9} -\tfrac{1}{5}\zeta_{5,3,3}) +342250235712000N^{2}(\tfrac{1}{1890}\pi^{6}\zeta_{5} -\tfrac{1}{150}\pi^{4}\zeta_{7} -\tfrac{3}{2}\pi^{2}\zeta_{9} \notag\\
&\qquad -\tfrac{1}{5}\zeta_{5,3,3}) +6848525376000N^{3}(\tfrac{1}{1890}\pi^{6}\zeta_{5} -\tfrac{1}{150}\pi^{4}\zeta_{7} -\tfrac{3}{2}\pi^{2}\zeta_{9} -\tfrac{1}{5}\zeta_{5,3,3}) +14895333129600000(\tfrac{1}{1890}\pi^{6}\zeta_{5} +\tfrac{1}{2}\zeta_{3}^{2}\zeta_{5} -\tfrac{1}{150}\pi^{4}\zeta_{7} \notag\\
&\qquad -\tfrac{3}{2}\pi^{2}\zeta_{9} +\tfrac{1}{5}\zeta_{3}\zeta_{5,3} -\tfrac{1}{5}\zeta_{5,3,3}) +2242493890560000N(\tfrac{1}{1890}\pi^{6}\zeta_{5} +\tfrac{1}{2}\zeta_{3}^{2}\zeta_{5} -\tfrac{1}{150}\pi^{4}\zeta_{7} -\tfrac{3}{2}\pi^{2}\zeta_{9} +\tfrac{1}{5}\zeta_{3}\zeta_{5,3} -\tfrac{1}{5}\zeta_{5,3,3}) \notag\\
&\qquad +109748247840000N^{2}(\tfrac{1}{1890}\pi^{6}\zeta_{5} +\tfrac{1}{2}\zeta_{3}^{2}\zeta_{5} -\tfrac{1}{150}\pi^{4}\zeta_{7} -\tfrac{3}{2}\pi^{2}\zeta_{9} +\tfrac{1}{5}\zeta_{3}\zeta_{5,3} -\tfrac{1}{5}\zeta_{5,3,3}) +1466942400000N^{3}(\tfrac{1}{1890}\pi^{6}\zeta_{5} +\tfrac{1}{2}\zeta_{3}^{2}\zeta_{5} \notag\\
&\qquad -\tfrac{1}{150}\pi^{4}\zeta_{7} -\tfrac{3}{2}\pi^{2}\zeta_{9} +\tfrac{1}{5}\zeta_{3}\zeta_{5,3} -\tfrac{1}{5}\zeta_{5,3,3}) -68632467716736000( -\tfrac{1}{945}\pi^{6}\zeta_{5} +\tfrac{1}{75}\pi^{4}\zeta_{7} +3\pi^{2}\zeta_{9} -\tfrac{1}{5}\zeta_{3}\zeta_{5,3} +\tfrac{2}{5}\zeta_{5,3,3}) \notag\\
&\qquad -6377896723968000N( -\tfrac{1}{945}\pi^{6}\zeta_{5} +\tfrac{1}{75}\pi^{4}\zeta_{7} +3\pi^{2}\zeta_{9} -\tfrac{1}{5}\zeta_{3}\zeta_{5,3} +\tfrac{2}{5}\zeta_{5,3,3}) -156413781216000N^{2}( -\tfrac{1}{945}\pi^{6}\zeta_{5} +\tfrac{1}{75}\pi^{4}\zeta_{7} \notag\\
&\qquad +3\pi^{2}\zeta_{9} -\tfrac{1}{5}\zeta_{3}\zeta_{5,3} +\tfrac{2}{5}\zeta_{5,3,3}) -1701653184000N^{3}( -\tfrac{1}{945}\pi^{6}\zeta_{5} +\tfrac{1}{75}\pi^{4}\zeta_{7} +3\pi^{2}\zeta_{9} -\tfrac{1}{5}\zeta_{3}\zeta_{5,3} +\tfrac{2}{5}\zeta_{5,3,3})\bigr)~,  \notag \\
f_8^{[3]}=&\tfrac{1}{20956320000}\bigl( -211066624908216000 +4481457427062000N +567577783773000N^{2} \notag\\
&\qquad +13112467656750N^{3} +148533375375N^{4} -1309770000N^{5} +247600923292800\pi^{4} +45775180836000N\pi^{4} \notag\\
&\qquad -2798978490000N^{2}\pi^{4} -588613548600N^{3}\pi^{4} -14144060700N^{4}\pi^{4} +130977000N^{5}\pi^{4} -17746188768000\pi^{6} \notag\\
&\qquad -7231333032000N\pi^{6} -925351812000N^{2}\pi^{6} -63360990000N^{3}\pi^{6} -169785000N^{4}\pi^{6} -20790000N^{5}\pi^{6} \notag\\
&\qquad +163641178185408\pi^{8} +12980101880592N\pi^{8} +451016003592N^{2}\pi^{8} -22032978660N^{3}\pi^{8} -2109041550N^{4}\pi^{8} \notag\\
&\qquad -13072312640000\pi^{10} -1076051984000N\pi^{10} -18420808000N^{2}\pi^{10} -1247920000N^{3}\pi^{10} -285005952000000\mathbf{P}_{7,11} \notag\\
&\qquad -42331766400000N\mathbf{P}_{7,11} -1466942400000N^{2}\mathbf{P}_{7,11} +100737714463848000\zeta_{3} +21509283763044000N\zeta_{3} \notag\\
&\qquad -494750031237000N^{2}\zeta_{3} -18957567321000N^{3}\zeta_{3} +245549130750N^{4}\zeta_{3} +13097700000N^{5}\zeta_{3} +1083214577491200\pi^{4}\zeta_{3} \notag\\
&\qquad +178310481148800N\pi^{4}\zeta_{3} +5942653516800N^{2}\pi^{4}\zeta_{3} +500192431200N^{3}\pi^{4}\zeta_{3} +52303482000N^{4}\pi^{4}\zeta_{3} +349272000N^{5}\pi^{4}\zeta_{3} \notag\\
&\qquad +72362505600000\pi^{6}\zeta_{3} +19011928320000N\pi^{6}\zeta_{3} +1485348480000N^{2}\pi^{6}\zeta_{3} +41690880000N^{3}\pi^{6}\zeta_{3} +138600000N^{4}\pi^{6}\zeta_{3} \notag\\
&\qquad +172460119265280\pi^{8}\zeta_{3} +18027800017920N\pi^{8}\zeta_{3} +596388925440N^{2}\pi^{8}\zeta_{3} +8103110400N^{3}\pi^{8}\zeta_{3} -671751761212224000\zeta_{3}^{2} \notag\\
&\qquad -36871896899376000N\zeta_{3}^{2} -1801050057576000N^{2}\zeta_{3}^{2} +34275633084000N^{3}\zeta_{3}^{2} -1279645290000N^{4}\zeta_{3}^{2} -31434480000N^{5}\zeta_{3}^{2} \notag\\
&\qquad +134120448000\pi^{4}\zeta_{3}^{2} +12557026944000N\pi^{4}\zeta_{3}^{2} +1701653184000N^{2}\pi^{4}\zeta_{3}^{2} +16765056000N^{3}\pi^{4}\zeta_{3}^{2} +324818712852480000\zeta_{3}^{3} \notag\\
&\qquad +12671867577600000N\zeta_{3}^{3} +544403280960000N^{2}\zeta_{3}^{3} +42136174080000N^{3}\zeta_{3}^{3} -73347120000N^{4}\zeta_{3}^{3} +71454799231200000\zeta_{5} \notag\\
&\qquad +6001334006976000N\zeta_{5} +648119426724000N^{2}\zeta_{5} +102183714864000N^{3}\zeta_{5} -1453189815000N^{4}\zeta_{5} -10478160000N^{5}\zeta_{5} \notag\\
&\qquad -1316783381760000\pi^{4}\zeta_{5} -292648023360000N\pi^{4}\zeta_{5} -14089632480000N^{2}\pi^{4}\zeta_{5} +270336528000N^{3}\pi^{4}\zeta_{5} \notag\\
&\qquad +15018696000N^{4}\pi^{4}\zeta_{5} +1484145568825920000\zeta_{5}^{2} +115604072337600000N\zeta_{5}^{2} +654455395440000N^{2}\zeta_{5}^{2} \notag\\
&\qquad -71576310960000N^{3}\zeta_{5}^{2} +1752012616650912000\zeta_{7} +67734745071840000N\zeta_{7} +3618126984780000N^{2}\zeta_{7} \notag\\
&\qquad +25757936820000N^{3}\zeta_{7} +13425797385000N^{4}\zeta_{7} +7858620000N^{5}\zeta_{7} -418307176702800000\zeta_{9} +16860127838400000N\zeta_{9} \notag\\
&\qquad +1493307487980000N^{2}\zeta_{9} +161907655140000N^{3}\zeta_{9} +6538371840000N^{4}\zeta_{9} -140088037139847720000\zeta_{11} \notag\\
&\qquad -14653820633150160000N\zeta_{11} -532311367051926000N^{2}\zeta_{11} -10343119744188000N^{3}\zeta_{11} -1992297098594880000(\zeta_{3}\zeta_{5} \notag\\
&\qquad +\tfrac{1}{5}\zeta_{5,3}) -188456036408640000N(\zeta_{3}\zeta_{5} +\tfrac{1}{5}\zeta_{5,3}) -5050253078640000N^{2}(\zeta_{3}\zeta_{5} +\tfrac{1}{5}\zeta_{5,3}) +2378542320000N^{3}(\zeta_{3}\zeta_{5} +\tfrac{1}{5}\zeta_{5,3}) \notag\\
&\qquad -2525236560000N^{4}(\zeta_{3}\zeta_{5} +\tfrac{1}{5}\zeta_{5,3}) -258980889998476800\zeta_{5,3} -18921682626739200N\zeta_{5,3} -1258595923939200N^{2}\zeta_{5,3} \notag\\
&\qquad +19837252512000N^{3}\zeta_{5,3} +1778143752000N^{4}\zeta_{5,3} -2615463566155440000( -\tfrac{3}{14}\zeta_{5}^{2} -\tfrac{1}{14}\zeta_{7,3}) -175697818314480000N( \notag\\
&\qquad -\tfrac{3}{14}\zeta_{5}^{2} -\tfrac{1}{14}\zeta_{7,3}) +241403708700000N^{2}( -\tfrac{3}{14}\zeta_{5}^{2} -\tfrac{1}{14}\zeta_{7,3}) -12372087420000N^{3}( -\tfrac{3}{14}\zeta_{5}^{2} -\tfrac{1}{14}\zeta_{7,3}) \notag\\
&\qquad -627375544432560000(\tfrac{3}{14}\zeta_{5}^{2} +\zeta_{3}\zeta_{7} +\tfrac{1}{14}\zeta_{7,3}) -23753978241840000N(\tfrac{3}{14}\zeta_{5}^{2} +\zeta_{3}\zeta_{7} +\tfrac{1}{14}\zeta_{7,3}) +262087596540000N^{2}(\tfrac{3}{14}\zeta_{5}^{2} \notag\\
&\qquad +\zeta_{3}\zeta_{7} +\tfrac{1}{14}\zeta_{7,3}) -18281769660000N^{3}(\tfrac{3}{14}\zeta_{5}^{2} +\zeta_{3}\zeta_{7} +\tfrac{1}{14}\zeta_{7,3}) -3316322886750720000(\tfrac{1}{1890}\pi^{6}\zeta_{5} -\tfrac{1}{150}\pi^{4}\zeta_{7} -\tfrac{3}{2}\pi^{2}\zeta_{9} \notag\\
&\qquad -\tfrac{1}{5}\zeta_{5,3,3}) -369138116350080000N(\tfrac{1}{1890}\pi^{6}\zeta_{5} -\tfrac{1}{150}\pi^{4}\zeta_{7} -\tfrac{3}{2}\pi^{2}\zeta_{9} -\tfrac{1}{5}\zeta_{5,3,3}) -16092022826880000N^{2}(\tfrac{1}{1890}\pi^{6}\zeta_{5} -\tfrac{1}{150}\pi^{4}\zeta_{7} \notag\\
&\qquad -\tfrac{3}{2}\pi^{2}\zeta_{9} -\tfrac{1}{5}\zeta_{5,3,3}) -422542280160000N^{3}(\tfrac{1}{1890}\pi^{6}\zeta_{5} -\tfrac{1}{150}\pi^{4}\zeta_{7} -\tfrac{3}{2}\pi^{2}\zeta_{9} -\tfrac{1}{5}\zeta_{5,3,3}) -784851905376000000(\tfrac{1}{1890}\pi^{6}\zeta_{5} \notag\\
&\qquad +\tfrac{1}{2}\zeta_{3}^{2}\zeta_{5} -\tfrac{1}{150}\pi^{4}\zeta_{7} -\tfrac{3}{2}\pi^{2}\zeta_{9} +\tfrac{1}{5}\zeta_{3}\zeta_{5,3} -\tfrac{1}{5}\zeta_{5,3,3}) -102068385249600000N(\tfrac{1}{1890}\pi^{6}\zeta_{5} +\tfrac{1}{2}\zeta_{3}^{2}\zeta_{5} -\tfrac{1}{150}\pi^{4}\zeta_{7} -\tfrac{3}{2}\pi^{2}\zeta_{9} +\tfrac{1}{5}\zeta_{3}\zeta_{5,3} \notag\\
&\qquad -\tfrac{1}{5}\zeta_{5,3,3}) -3947122872000000N^{2}(\tfrac{1}{1890}\pi^{6}\zeta_{5} +\tfrac{1}{2}\zeta_{3}^{2}\zeta_{5} -\tfrac{1}{150}\pi^{4}\zeta_{7} -\tfrac{3}{2}\pi^{2}\zeta_{9} +\tfrac{1}{5}\zeta_{3}\zeta_{5,3} -\tfrac{1}{5}\zeta_{5,3,3}) \notag\\
&\qquad -43536754800000N^{3}(\tfrac{1}{1890}\pi^{6}\zeta_{5} +\tfrac{1}{2}\zeta_{3}^{2}\zeta_{5} -\tfrac{1}{150}\pi^{4}\zeta_{7} -\tfrac{3}{2}\pi^{2}\zeta_{9} +\tfrac{1}{5}\zeta_{3}\zeta_{5,3} -\tfrac{1}{5}\zeta_{5,3,3}) +2587040771293440000( -\tfrac{1}{945}\pi^{6}\zeta_{5} \notag\\
&\qquad +\tfrac{1}{75}\pi^{4}\zeta_{7} +3\pi^{2}\zeta_{9} -\tfrac{1}{5}\zeta_{3}\zeta_{5,3} +\tfrac{2}{5}\zeta_{5,3,3}) +250406187514560000N( -\tfrac{1}{945}\pi^{6}\zeta_{5} +\tfrac{1}{75}\pi^{4}\zeta_{7} +3\pi^{2}\zeta_{9} -\tfrac{1}{5}\zeta_{3}\zeta_{5,3} +\tfrac{2}{5}\zeta_{5,3,3}) \notag\\
&\qquad +7713308877120000N^{2}( -\tfrac{1}{945}\pi^{6}\zeta_{5} +\tfrac{1}{75}\pi^{4}\zeta_{7} +3\pi^{2}\zeta_{9} -\tfrac{1}{5}\zeta_{3}\zeta_{5,3} +\tfrac{2}{5}\zeta_{5,3,3}) +114893024400000N^{3}( -\tfrac{1}{945}\pi^{6}\zeta_{5} +\tfrac{1}{75}\pi^{4}\zeta_{7} \notag\\
&\qquad +3\pi^{2}\zeta_{9} -\tfrac{1}{5}\zeta_{3}\zeta_{5,3} +\tfrac{2}{5}\zeta_{5,3,3})\bigr)~,  \notag \\
f_8^{[2]}=&\tfrac{1}{502951680000}\bigl(3695789490618456000 +102665320261812000N +19106162844961500N^{2} \notag\\
&\qquad +358058046307500N^{3} -37880518512375N^{4} -471697293375N^{5} -7858620000N^{6} -1098160205788800\pi^{4} \notag\\
&\qquad +1245299767588800N\pi^{4} +405851793732000N^{2}\pi^{4} +31290073491600N^{3}\pi^{4} +1072544457600N^{4}\pi^{4} +23890204800N^{5}\pi^{4} \notag\\
&\qquad -261954000N^{6}\pi^{4} +2676859149888000\pi^{6} +1105517929824000N\pi^{6} +177609967920000N^{2}\pi^{6} +11756589768000N^{3}\pi^{6} \notag\\
&\qquad +153679680000N^{4}\pi^{6} +2827440000N^{5}\pi^{6} +83160000N^{6}\pi^{6} -5521167372365568\pi^{8} -230015600648064N\pi^{8} \notag\\
&\qquad +36571799436480N^{2}\pi^{8} +4795875608832N^{3}\pi^{8} +163965962160N^{4}\pi^{8} +502113956864000\pi^{10} +63327617920000N\pi^{10} \notag\\
&\qquad +4453289984000N^{2}\pi^{10} +208501408000N^{3}\pi^{10} +10549914439680000\mathbf{P}_{7,11} +1400217477120000N\mathbf{P}_{7,11} \notag\\
&\qquad +42247941120000N^{2}\mathbf{P}_{7,11} -1365953755608288000\zeta_{3} -342070352948016000N\zeta_{3} +29367014341896000N^{2}\zeta_{3} \notag\\
&\qquad +2007590832324000N^{3}\zeta_{3} -98600009508000N^{4}\zeta_{3} -1861707078000N^{5}\zeta_{3} -15717240000N^{6}\zeta_{3} -39156149610547200\pi^{4}\zeta_{3} \notag\\
&\qquad -6544171431705600N\pi^{4}\zeta_{3} -310664870208000N^{2}\pi^{4}\zeta_{3} -36194079398400N^{3}\pi^{4}\zeta_{3} -2843213788800N^{4}\pi^{4}\zeta_{3} \notag\\
&\qquad -25147584000N^{5}\pi^{4}\zeta_{3} -1535828152320000\pi^{6}\zeta_{3} -197923461120000N\pi^{6}\zeta_{3} -1168231680000N^{2}\pi^{6}\zeta_{3} \notag\\
&\qquad -630685440000N^{3}\pi^{6}\zeta_{3} -9979200000N^{4}\pi^{6}\zeta_{3} -6153400170086400\pi^{8}\zeta_{3} -612628484751360N\pi^{8}\zeta_{3} \notag\\
&\qquad -20069783838720N^{2}\pi^{8}\zeta_{3} -311159439360N^{3}\pi^{8}\zeta_{3} +23231910944398464000\zeta_{3}^{2} +1508950927737792000N\zeta_{3}^{2} \notag\\
&\qquad +97211066531040000N^{2}\zeta_{3}^{2} +1707782907600000N^{3}\zeta_{3}^{2} +71758630944000N^{4}\zeta_{3}^{2} +1634592960000N^{5}\zeta_{3}^{2} \notag\\
&\qquad +15717240000N^{6}\zeta_{3}^{2} +1272534810624000\pi^{4}\zeta_{3}^{2} +564244724736000N\pi^{4}\zeta_{3}^{2} +97639686144000N^{2}\pi^{4}\zeta_{3}^{2} \notag\\
&\qquad +5666588928000N^{3}\pi^{4}\zeta_{3}^{2} -10602489655296000000\zeta_{3}^{3} -480081461207040000N\zeta_{3}^{3} -33365479150080000N^{2}\zeta_{3}^{3} \notag\\
&\qquad -2452057090560000N^{3}\zeta_{3}^{3} +5280992640000N^{4}\zeta_{3}^{3} -3371679760458240000\zeta_{5} -809564327199936000N\zeta_{5} \notag\\
&\qquad -114556285676448000N^{2}\zeta_{5} -7938013018320000N^{3}\zeta_{5} +221130040824000N^{4}\zeta_{5} -1713179160000N^{5}\zeta_{5} \notag\\
&\qquad -47151720000N^{6}\zeta_{5} +42243381024768000\pi^{4}\zeta_{5} +7017550670592000N\pi^{4}\zeta_{5} -130775819328000N^{2}\pi^{4}\zeta_{5} \notag\\
&\qquad -46510456608000N^{3}\pi^{4}\zeta_{5} -1081346112000N^{4}\pi^{4}\zeta_{5} -54707306247982080000\zeta_{5}^{2} -4304906099746560000N\zeta_{5}^{2} \notag\\
&\qquad -8161313086080000N^{2}\zeta_{5}^{2} +4862955968640000N^{3}\zeta_{5}^{2} -60265382944469472000\zeta_{7} -4413886830749088000N\zeta_{7} \notag\\
&\qquad -433450510998120000N^{2}\zeta_{7} -23391837315000000N^{3}\zeta_{7} -1336945107960000N^{4}\zeta_{7} -565820640000N^{5}\zeta_{7} \notag\\
&\qquad +3223749768180480000\zeta_{9} -4158178636993920000N\zeta_{9} -575480416119840000N^{2}\zeta_{9} -41306297986800000N^{3}\zeta_{9} \notag\\
&\qquad -470762772480000N^{4}\zeta_{9} +4935716565486182784000\zeta_{11} +500712192385751808000N\zeta_{11} +19009862531540496000N^{2}\zeta_{11} \notag\\
&\qquad +446834830586760000N^{3}\zeta_{11} +72863009225233920000(\zeta_{3}\zeta_{5} +\tfrac{1}{5}\zeta_{5,3}) +6508490810088960000N(\zeta_{3}\zeta_{5} +\tfrac{1}{5}\zeta_{5,3}) \notag\\
&\qquad +88639952607360000N^{2}(\zeta_{3}\zeta_{5} +\tfrac{1}{5}\zeta_{5,3}) -3255270923520000N^{3}(\zeta_{3}\zeta_{5} +\tfrac{1}{5}\zeta_{5,3}) +186804636480000N^{4}(\zeta_{3}\zeta_{5} +\tfrac{1}{5}\zeta_{5,3}) \notag\\
&\qquad +9390844870873804800\zeta_{5,3} +602109582791270400N\zeta_{5,3} +5414526311040000N^{2}\zeta_{5,3} -3958166014387200N^{3}\zeta_{5,3} \notag\\
&\qquad -126986916672000N^{4}\zeta_{5,3} +89373606211169280000( -\tfrac{3}{14}\zeta_{5}^{2} -\tfrac{1}{14}\zeta_{7,3}) +6055679933835840000N( -\tfrac{3}{14}\zeta_{5}^{2} -\tfrac{1}{14}\zeta_{7,3}) \notag\\
&\qquad +37403447669280000N^{2}( -\tfrac{3}{14}\zeta_{5}^{2} -\tfrac{1}{14}\zeta_{7,3}) +3037388064480000N^{3}( -\tfrac{3}{14}\zeta_{5}^{2} -\tfrac{1}{14}\zeta_{7,3}) +20760398861368320000(\tfrac{3}{14}\zeta_{5}^{2} \notag\\
&\qquad +\zeta_{3}\zeta_{7} +\tfrac{1}{14}\zeta_{7,3}) +495519940238400000N(\tfrac{3}{14}\zeta_{5}^{2} +\zeta_{3}\zeta_{7} +\tfrac{1}{14}\zeta_{7,3}) -18289397760480000N^{2}(\tfrac{3}{14}\zeta_{5}^{2} +\zeta_{3}\zeta_{7} +\tfrac{1}{14}\zeta_{7,3}) \notag\\
&\qquad +1039915467360000N^{3}(\tfrac{3}{14}\zeta_{5}^{2} +\zeta_{3}\zeta_{7} +\tfrac{1}{14}\zeta_{7,3}) +115978854829178880000(\tfrac{1}{1890}\pi^{6}\zeta_{5} -\tfrac{1}{150}\pi^{4}\zeta_{7} -\tfrac{3}{2}\pi^{2}\zeta_{9} -\tfrac{1}{5}\zeta_{5,3,3}) \notag\\
&\qquad +12544490035123200000N(\tfrac{1}{1890}\pi^{6}\zeta_{5} -\tfrac{1}{150}\pi^{4}\zeta_{7} -\tfrac{3}{2}\pi^{2}\zeta_{9} -\tfrac{1}{5}\zeta_{5,3,3}) +581653558886400000N^{2}(\tfrac{1}{1890}\pi^{6}\zeta_{5} -\tfrac{1}{150}\pi^{4}\zeta_{7} \notag\\
&\qquad -\tfrac{3}{2}\pi^{2}\zeta_{9} -\tfrac{1}{5}\zeta_{5,3,3}) +18917521539840000N^{3}(\tfrac{1}{1890}\pi^{6}\zeta_{5} -\tfrac{1}{150}\pi^{4}\zeta_{7} -\tfrac{3}{2}\pi^{2}\zeta_{9} -\tfrac{1}{5}\zeta_{5,3,3}) +29295446623027200000(\tfrac{1}{1890}\pi^{6}\zeta_{5} \notag\\
&\qquad +\tfrac{1}{2}\zeta_{3}^{2}\zeta_{5} -\tfrac{1}{150}\pi^{4}\zeta_{7} -\tfrac{3}{2}\pi^{2}\zeta_{9} +\tfrac{1}{5}\zeta_{3}\zeta_{5,3} -\tfrac{1}{5}\zeta_{5,3,3}) +3111113236492800000N(\tfrac{1}{1890}\pi^{6}\zeta_{5} +\tfrac{1}{2}\zeta_{3}^{2}\zeta_{5} -\tfrac{1}{150}\pi^{4}\zeta_{7} -\tfrac{3}{2}\pi^{2}\zeta_{9} \notag\\
&\qquad +\tfrac{1}{5}\zeta_{3}\zeta_{5,3} -\tfrac{1}{5}\zeta_{5,3,3}) +79989435187200000N^{2}(\tfrac{1}{1890}\pi^{6}\zeta_{5} +\tfrac{1}{2}\zeta_{3}^{2}\zeta_{5} -\tfrac{1}{150}\pi^{4}\zeta_{7} -\tfrac{3}{2}\pi^{2}\zeta_{9} +\tfrac{1}{5}\zeta_{3}\zeta_{5,3} -\tfrac{1}{5}\zeta_{5,3,3}) \notag\\
&\qquad +670183113600000N^{3}(\tfrac{1}{1890}\pi^{6}\zeta_{5} +\tfrac{1}{2}\zeta_{3}^{2}\zeta_{5} -\tfrac{1}{150}\pi^{4}\zeta_{7} -\tfrac{3}{2}\pi^{2}\zeta_{9} +\tfrac{1}{5}\zeta_{3}\zeta_{5,3} -\tfrac{1}{5}\zeta_{5,3,3}) -91014136012800000000( -\tfrac{1}{945}\pi^{6}\zeta_{5} \notag\\
&\qquad +\tfrac{1}{75}\pi^{4}\zeta_{7} +3\pi^{2}\zeta_{9} -\tfrac{1}{5}\zeta_{3}\zeta_{5,3} +\tfrac{2}{5}\zeta_{5,3,3}) -8866829896404480000N( -\tfrac{1}{945}\pi^{6}\zeta_{5} +\tfrac{1}{75}\pi^{4}\zeta_{7} +3\pi^{2}\zeta_{9} -\tfrac{1}{5}\zeta_{3}\zeta_{5,3} +\tfrac{2}{5}\zeta_{5,3,3}) \notag\\
&\qquad -312409441935360000N^{2}( -\tfrac{1}{945}\pi^{6}\zeta_{5} +\tfrac{1}{75}\pi^{4}\zeta_{7} +3\pi^{2}\zeta_{9} -\tfrac{1}{5}\zeta_{3}\zeta_{5,3} +\tfrac{2}{5}\zeta_{5,3,3}) -5413520407680000N^{3}( -\tfrac{1}{945}\pi^{6}\zeta_{5} +\tfrac{1}{75}\pi^{4}\zeta_{7} \notag\\
&\qquad +3\pi^{2}\zeta_{9} -\tfrac{1}{5}\zeta_{3}\zeta_{5,3} +\tfrac{2}{5}\zeta_{5,3,3})\bigr)~, \notag \\
f_8^{[1]}=&\tfrac{1}{502951680000}\bigl( -1266160163875992000 -172918342299780000N -28416151555753500N^{2} -574267805149500N^{3} \notag\\
&\qquad +34315717503375N^{4} +503131773375N^{5} +7858620000N^{6} -1652597652182400\pi^{4} -1522598683636800N\pi^{4} \notag\\
&\qquad -302678591292000N^{2}\pi^{4} -18608286589200N^{3}\pi^{4} -758234584800N^{4}\pi^{4} -27033652800N^{5}\pi^{4} +261954000N^{6}\pi^{4} \notag\\
&\qquad -2083387876416000\pi^{6} -898456116096000N\pi^{6} -148915709712000N^{2}\pi^{6} -9739543968000N^{3}\pi^{6} -141787800000N^{4}\pi^{6} \notag\\
&\qquad -2328480000N^{5}\pi^{6} -83160000N^{6}\pi^{6} +2527291047891456\pi^{8} +3756375697536N\pi^{8} -39744297286848N^{2}\pi^{8} \notag\\
&\qquad -3946485688992N^{3}\pi^{8} -113284931760N^{4}\pi^{8} -267071575040000\pi^{10} -42357561088000N\pi^{10} -3751719680000N^{2}\pi^{10} \notag\\
&\qquad -163637824000N^{3}\pi^{10} -5134130749440000\mathbf{P}_{7,11} -619636469760000N\mathbf{P}_{7,11} -16094453760000N^{2}\mathbf{P}_{7,11} \notag\\
&\qquad +144268374118176000\zeta_{3} +22494608191440000N\zeta_{3} -29286455104368000N^{2}\zeta_{3} -1902695020380000N^{3}\zeta_{3} \notag\\
&\qquad +95724540450000N^{4}\zeta_{3} +1547362278000N^{5}\zeta_{3} +15717240000N^{6}\zeta_{3} +18818547355238400\pi^{4}\zeta_{3} \notag\\
&\qquad +3108320736998400N\pi^{4}\zeta_{3} +172165389580800N^{2}\pi^{4}\zeta_{3} +23812247289600N^{3}\pi^{4}\zeta_{3} +1724146300800N^{4}\pi^{4}\zeta_{3} \notag\\
&\qquad +16765056000N^{5}\pi^{4}\zeta_{3} +189258854400000\pi^{6}\zeta_{3} -136281277440000N\pi^{6}\zeta_{3} -24157647360000N^{2}\pi^{6}\zeta_{3} \notag\\
&\qquad -194261760000N^{3}\pi^{6}\zeta_{3} +6652800000N^{4}\pi^{6}\zeta_{3} +2978773764341760\pi^{8}\zeta_{3} +282088257454080N\pi^{8}\zeta_{3} \notag\\
&\qquad +9023623741440N^{2}\pi^{8}\zeta_{3} +155579719680N^{3}\pi^{8}\zeta_{3} -11392621933004928000\zeta_{3}^{2} -859154432387328000N\zeta_{3}^{2} \notag\\
&\qquad -67311318434976000N^{2}\zeta_{3}^{2} -2109396110976000N^{3}\zeta_{3}^{2} -42241654224000N^{4}\zeta_{3}^{2} -880165440000N^{5}\zeta_{3}^{2} -15717240000N^{6}\zeta_{3}^{2} \notag\\
&\qquad -1520389398528000\pi^{4}\zeta_{3}^{2} -762608867328000N\pi^{4}\zeta_{3}^{2} -114538862592000N^{2}\pi^{4}\zeta_{3}^{2} -5163637248000N^{3}\pi^{4}\zeta_{3}^{2} \notag\\
&\qquad +5017993171107840000\zeta_{3}^{3} +263880640235520000N\zeta_{3}^{3} +22734086538240000N^{2}\zeta_{3}^{3} +1551438282240000N^{3}\zeta_{3}^{3} \notag\\
&\qquad -3520661760000N^{4}\zeta_{3}^{3} +2072348522576640000\zeta_{5} +606457073642112000N\zeta_{5} +90748485317952000N^{2}\zeta_{5} \notag\\
&\qquad +5547351658464000N^{3}\zeta_{5} -191094395184000N^{4}\zeta_{5} +1964655000000N^{5}\zeta_{5} +47151720000N^{6}\zeta_{5} \notag\\
&\qquad -18318439028736000\pi^{4}\zeta_{5} -1991051580672000N\pi^{4}\zeta_{5} +309449403648000N^{2}\pi^{4}\zeta_{5} +36036487872000N^{3}\pi^{4}\zeta_{5} \notag\\
&\qquad +720897408000N^{4}\pi^{4}\zeta_{5} +27437761062835200000\zeta_{5}^{2} +2210598706821120000N\zeta_{5}^{2} +4007686636800000N^{2}\zeta_{5}^{2} \notag\\
&\qquad -3115450356480000N^{3}\zeta_{5}^{2} +29906968076403264000\zeta_{7} +3003166528040448000N\zeta_{7} +346568107319280000N^{2}\zeta_{7} \notag\\
&\qquad +20680912042560000N^{3}\zeta_{7} +1006867350720000N^{4}\zeta_{7} +377213760000N^{5}\zeta_{7} +2755150190876160000\zeta_{9} \notag\\
&\qquad +3521089408636800000N\zeta_{9} +502807314240000000N^{2}\zeta_{9} +34028814204000000N^{3}\zeta_{9} +313841848320000N^{4}\zeta_{9} \notag\\
&\qquad -2376400533398470656000\zeta_{11} -232287086460223872000N\zeta_{11} -9008656490411424000N^{2}\zeta_{11} \notag\\
&\qquad -241152784011216000N^{3}\zeta_{11} -36028772593228800000(\zeta_{3}\zeta_{5} +\tfrac{1}{5}\zeta_{5,3}) -3066242234711040000N(\zeta_{3}\zeta_{5} +\tfrac{1}{5}\zeta_{5,3}) \notag\\
&\qquad -9905633337600000N^{2}(\zeta_{3}\zeta_{5} +\tfrac{1}{5}\zeta_{5,3}) +3037995797760000N^{3}(\zeta_{3}\zeta_{5} +\tfrac{1}{5}\zeta_{5,3}) -127582076160000N^{4}(\zeta_{3}\zeta_{5} +\tfrac{1}{5}\zeta_{5,3}) \notag\\
&\qquad -4589922305254809600\zeta_{5,3} -248892371694489600N\zeta_{5,3} +12381543749836800N^{2}\zeta_{5,3} +3127088658355200N^{3}\zeta_{5,3} \notag\\
&\qquad +84588090048000N^{4}\zeta_{5,3} -42793475203987200000( -\tfrac{3}{14}\zeta_{5}^{2} -\tfrac{1}{14}\zeta_{7,3}) -2922954989391360000N( -\tfrac{3}{14}\zeta_{5}^{2} -\tfrac{1}{14}\zeta_{7,3}) \notag\\
&\qquad -35820344387520000N^{2}( -\tfrac{3}{14}\zeta_{5}^{2} -\tfrac{1}{14}\zeta_{7,3}) -2379087184320000N^{3}( -\tfrac{3}{14}\zeta_{5}^{2} -\tfrac{1}{14}\zeta_{7,3}) -9538511303059200000(\tfrac{3}{14}\zeta_{5}^{2} \notag\\
&\qquad +\zeta_{3}\zeta_{7} +\tfrac{1}{14}\zeta_{7,3}) -80728774156800000N(\tfrac{3}{14}\zeta_{5}^{2} +\zeta_{3}\zeta_{7} +\tfrac{1}{14}\zeta_{7,3}) +14766535586880000N^{2}(\tfrac{3}{14}\zeta_{5}^{2} +\zeta_{3}\zeta_{7} +\tfrac{1}{14}\zeta_{7,3}) \notag\\
&\qquad -558905054400000N^{3}(\tfrac{3}{14}\zeta_{5}^{2} +\zeta_{3}\zeta_{7} +\tfrac{1}{14}\zeta_{7,3}) -55481670101975040000(\tfrac{1}{1890}\pi^{6}\zeta_{5} -\tfrac{1}{150}\pi^{4}\zeta_{7} -\tfrac{3}{2}\pi^{2}\zeta_{9} -\tfrac{1}{5}\zeta_{5,3,3}) \notag\\
&\qquad -5765552382965760000N(\tfrac{1}{1890}\pi^{6}\zeta_{5} -\tfrac{1}{150}\pi^{4}\zeta_{7} -\tfrac{3}{2}\pi^{2}\zeta_{9} -\tfrac{1}{5}\zeta_{5,3,3}) -277717846855680000N^{2}(\tfrac{1}{1890}\pi^{6}\zeta_{5} -\tfrac{1}{150}\pi^{4}\zeta_{7} -\tfrac{3}{2}\pi^{2}\zeta_{9} \notag\\
&\qquad -\tfrac{1}{5}\zeta_{5,3,3}) -10420152906240000N^{3}(\tfrac{1}{1890}\pi^{6}\zeta_{5} -\tfrac{1}{150}\pi^{4}\zeta_{7} -\tfrac{3}{2}\pi^{2}\zeta_{9} -\tfrac{1}{5}\zeta_{5,3,3}) -14173468042567680000(\tfrac{1}{1890}\pi^{6}\zeta_{5} +\tfrac{1}{2}\zeta_{3}^{2}\zeta_{5} \notag\\
&\qquad -\tfrac{1}{150}\pi^{4}\zeta_{7} -\tfrac{3}{2}\pi^{2}\zeta_{9} +\tfrac{1}{5}\zeta_{3}\zeta_{5,3} -\tfrac{1}{5}\zeta_{5,3,3}) -1230109159910400000N(\tfrac{1}{1890}\pi^{6}\zeta_{5} +\tfrac{1}{2}\zeta_{3}^{2}\zeta_{5} -\tfrac{1}{150}\pi^{4}\zeta_{7} -\tfrac{3}{2}\pi^{2}\zeta_{9} +\tfrac{1}{5}\zeta_{3}\zeta_{5,3} \notag\\
&\qquad -\tfrac{1}{5}\zeta_{5,3,3}) -12919822755840000N^{2}(\tfrac{1}{1890}\pi^{6}\zeta_{5} +\tfrac{1}{2}\zeta_{3}^{2}\zeta_{5} -\tfrac{1}{150}\pi^{4}\zeta_{7} -\tfrac{3}{2}\pi^{2}\zeta_{9} +\tfrac{1}{5}\zeta_{3}\zeta_{5,3} -\tfrac{1}{5}\zeta_{5,3,3}) \notag\\
&\qquad +22632825600000N^{3}(\tfrac{1}{1890}\pi^{6}\zeta_{5} +\tfrac{1}{2}\zeta_{3}^{2}\zeta_{5} -\tfrac{1}{150}\pi^{4}\zeta_{7} -\tfrac{3}{2}\pi^{2}\zeta_{9} +\tfrac{1}{5}\zeta_{3}\zeta_{5,3} -\tfrac{1}{5}\zeta_{5,3,3}) +44066694867148800000( -\tfrac{1}{945}\pi^{6}\zeta_{5} \notag\\
&\qquad +\tfrac{1}{75}\pi^{4}\zeta_{7} +3\pi^{2}\zeta_{9} -\tfrac{1}{5}\zeta_{3}\zeta_{5,3} +\tfrac{2}{5}\zeta_{5,3,3}) +4285202632381440000N( -\tfrac{1}{945}\pi^{6}\zeta_{5} +\tfrac{1}{75}\pi^{4}\zeta_{7} +3\pi^{2}\zeta_{9} -\tfrac{1}{5}\zeta_{3}\zeta_{5,3} +\tfrac{2}{5}\zeta_{5,3,3}) \notag\\
&\qquad +163507579361280000N^{2}( -\tfrac{1}{945}\pi^{6}\zeta_{5} +\tfrac{1}{75}\pi^{4}\zeta_{7} +3\pi^{2}\zeta_{9} -\tfrac{1}{5}\zeta_{3}\zeta_{5,3} +\tfrac{2}{5}\zeta_{5,3,3}) +3064484586240000N^{3}( -\tfrac{1}{945}\pi^{6}\zeta_{5} +\tfrac{1}{75}\pi^{4}\zeta_{7} \notag\\
&\qquad +3\pi^{2}\zeta_{9} -\tfrac{1}{5}\zeta_{3}\zeta_{5,3} +\tfrac{2}{5}\zeta_{5,3,3})\bigr)~.\nonumber
\end{align}
}

\end{document}